\documentclass[aip,reprint]{revtex4-1}

\usepackage{graphicx}% Include figure files
\usepackage{dcolumn}% Align table columns on decimal point
\usepackage{bm}% bold math
\usepackage[utf8]{inputenc}
\usepackage[T1]{fontenc}
\usepackage{mathptmx}
\usepackage{etoolbox}
\usepackage{multirow}

\usepackage{upgreek}
\usepackage{textcomp}
\DeclareUnicodeCharacter{2212}{\textminus}

\usepackage[dvipsnames]{xcolor}

\makeatletter
\def\@email#1#2{%
 \endgroup
 \patchcmd{\titleblock@produce}
  {\frontmatter@RRAPformat}
  {\frontmatter@RRAPformat{\produce@RRAP{*#1\href{mailto:#2}{#2}}}\frontmatter@RRAPformat}
  {}{}
}%
\makeatother

\draft % marks overfull lines with a black rule on the right

\begin{document}

%\preprint{}

\title{A pulsed electron paramagnetic resonance and dynamic nuclear polarization spectrometer with shaped microwave and radiofrequency pulses}




\author{Julian Stropp}
\affiliation{Institute of Molecular Physical Science, ETH Zurich, Vladimir-Prelog-Weg 2, 8093 Zurich, Switzerland}
\author{Nino Wili}%
\affiliation{Institute of Molecular Physical Science, ETH Zurich, Vladimir-Prelog-Weg 2, 8093 Zurich, Switzerland}
\affiliation{Interdisciplinary Nanoscience Center (iNANO) and Department of Chemistry, Aarhus University, Gustav Wieds Vej 14, 8000 Aarhus C, Denmark}
\author{Hugo Karas}%
\affiliation{Institute of Molecular Physical Science, ETH Zurich, Vladimir-Prelog-Weg 2, 8093 Zurich, Switzerland}
\author{Philipp Pestlin}%
\affiliation{Institute of Molecular Physical Science, ETH Zurich, Vladimir-Prelog-Weg 2, 8093 Zurich, Switzerland}
\author{Andrin Doll}%
\affiliation{PSI Center for Neutron and Muon Sciences CNM, Forschungsstrasse 111, 5232 Villigen, Switzerland}
\author{Niels Chr. Nielsen}%
\affiliation{Interdisciplinary Nanoscience Center (iNANO) and Department of Chemistry, Aarhus University, Gustav Wieds Vej 14, 8000 Aarhus C, Denmark}
\author{Gunnar Jeschke}%
\affiliation{Institute of Molecular Physical Science, ETH Zurich, Vladimir-Prelog-Weg 2, 8093 Zurich, Switzerland}
\author{Daniel Klose}
\email{daniel.klose@phys.chem.ethz.ch}
\affiliation{Institute of Molecular Physical Science, ETH Zurich, Vladimir-Prelog-Weg 2, 8093 Zurich, Switzerland}

%\thanks{}


\date{\today}

\begin{abstract}

We present the open design and implementation of an X-/Q-band pulse EPR/ENDOR/DNP spectrometer based on arbitrary waveform generators (AWGs) for both microwave (MW) and radiofrequency (RF) pulse generation. The dual-AWG architecture enables optimal control of electron and nuclear spins through shaped pulses in arbitrary pulse sequences, facilitating method development and state-of-the-art pulse electron paramagnetic resonance (EPR), electron-nuclear double resonance (ENDOR) and dynamic nuclear polarization (DNP) experiments. MW frequency up and downconversion is achieved through sequential single-sideband mixing, from pulse generation and detection at an intermediate-frequency (IF) stage to X band (8.8 - 10.4~GHz) and subsequently to Q band (32.6 - 35.0~GHz). The filtering scheme ensures high signal fidelity (> 50 dB dynamic range) and sensitivity while maintaining >1~GHz instantaneous bandwidth, sufficient for broadband pulse generation and echo detection. Spectrometer performance is characterized through MW frequency-response measurements, spurious-signal analysis, and sensitivity benchmarking against other pulse EPR instruments. 
The MATLAB-based control software enables automated 2D hyperfine sub-level correlation (HYSCORE) experiments, from initial echo search to HYSCORE acquisition, including automated $\tau$ value selection based on 3-pulse electron spin echo envelope modulation (ESEEM) analysis. The non-blocking asynchronous acquisition architecture enables broadband transient detection over time windows of up to 50 \textmu s without data-transfer bottlenecks for single shots down to sub-millisecond repetition times, facilitating efficient echo-train acquisition with up to circa threefold sensitivity enhancement. These demanding experiments are used to study current limitations, as well as to highlight pathways for further performance improvements within this modern spectrometer architecture.
\end{abstract}


\maketitle %\maketitle must follow title, authors, abstract and \pacs

\section{Introduction}
%\label{}
Electron Paramagnetic Resonance (EPR) spectroscopy is uniquely sensitive and informative to study the structure and function of paramagnetic systems by probing the electron spin transitions in an external magnetic field. The widespread presence of paramagnetic species has enabled this spectroscopic technique to find applications across a broad spectrum of research areas, ranging from spin physics, spin chemistry, and photophysics to chemical catalysis, biocatalysis, enzymology, and structural biology, materials science, as well as environmental science and geochemistry. The information accessible by EPR is encoded in the electron spin's interactions to neighboring spins and its local environment.\cite{Roessler2018} While conventional continuous wave (CW) EPR spectroscopy resolves larger interactions, pulse EPR spectroscopy can also probe smaller interactions between electron and nuclear spins, that are unresolved in the linewidth of CW EPR spectra. Thus, pulse EPR provides important structural information such as electron-electron distances via the dipolar coupling.\cite{Galazzo2023, Jeschke2016, Jeschke2025} Furthermore, pulse EPR techniques such as hyperfine spectroscopy and Electron Nuclear Double Resonance (ENDOR) spectroscopy are well established for elucidating interactions between electron spins and surrounding nuclei, thereby offering detailed insights into the local environment of the paramagnetic center.\cite{Roessler2018,Agrachev2024,Chiesa2021,Harmer2016,Sielaff2025}\\
From a technical viewpoint,\cite{Reijerse2017} the requirements of pulse EPR experiments are, first, an external magnet to split the spin energy levels via the Zeeman interaction and, second, a microwave (MW) bridge for pulsed excitation of electron spin transitions and detection of signals arising from these transitions. Third, a cryostat is used to cool the sample to sufficiently low temperatures, thereby extending electron spin relaxation times ($T_1$: ca. 1 - 100 ms, $T_2$: ca. 0.1 - 100 \textmu s) and allowing coherent spin manipulation with the desired pulse sequences. The faster electron spin relaxation compared to nuclear relaxation in NMR (ca. 1~ms - 1~s) and the broader line shapes due to more anisotropic interactions necessitate the use of high power MW pulses on the time scale of nanoseconds. Apart from supplying sufficient MW power with amplifiers, also facilitated by resonators to increase excitation efficiency, the formation of such pulses is a critical step.\cite{Endeward2023} \\
Since the first observation of a spin echo by Blume\cite{Blume1958}, historically the design of pulse EPR spectrometers evolved toward a homodyne architecture comprising a low power CW MW source and a pulse forming unit (PFU) at X- (9.5 GHz) or Q-band (34.5 GHz) frequencies. In the PFU fast switches cut out pulses of specific length, which are subsequently amplified (typically 1 kW in X band, 10 - 300 W in Q band).\cite{Stoll2017,Schweiger2001} The weak response from the electron spins, the spin echo, is amplified with a low-noise amplifier (LNA), that is protected against high-power pulse reflections from the resonator by a switch. The amplified signal is downconverted with quadrature mixers with a reference signal from the CW source to DC and finally digitized for detection. 
First implementations of this homodyne design using high-power TWT amplifiers were reported by Quine et al.\cite{Quine1987} for X band or by Davoust et al.\cite{Davoust1996} for Q band followed by adaptations and extensions in other laboratories\cite{Shane1998,Gromov2001} while the design also became commercially available.\cite{Weber2024} At higher MW frequencies (e.g., W-band), pulses are typically generated either by directly gating the MW source,\cite{Prisner1992,Morley2008,Grishin2004,Bresgunov1991} by generating pulses at a lower frequency followed by frequency multiplication,\cite{Moebius2005} or frequency conversion via mixing,\cite{Hoefer2004_E680} or by pulse gating after frequency multiplication.\cite{Goldfarb2008,Gromov1999} Aside from FPGA-based improvements in pulse timing resolution,\cite{Shi2018} further advances within this conventional spectrometer architecture have largely plateaued about 20 years ago.\cite{Weber2024} \\
Around 2010, advances in high-speed digital electronics enabled a step into a new era of pulse EPR.\cite{Jeschke2019} Arbitrary waveform generators (AWGs) with sampling rates of several GSa/s allowed broadband pulse generation beyond conventional monochromatic, rectangular pulses with nanosecond rise times.\cite{Brown2008} Fast digitizers offered an increased detection bandwidth. Early approaches extended commercial PFU-based spectrometers with external AWGs,\cite{Spindler2012,Schps2015,Doll2013} but were soon followed by fully AWG-based designs. While current AWG sampling rates are sufficient for direct MW pulse generation, the required modulation bandwidth is typically much smaller than the carrier frequency, making frequency upconversion using a local oscillator a common approach.\cite{spindler2016} This is done either by generating pulses at an intermediate-frequency (IF) signal and filtering a single sideband after mixing,\cite{Doll2017,Endeward2023,Maly2025} or via IQ mixing of two quadrature AWG channels.\cite{Doll2017,Maly2025,spindler2016,Endeward2023} IQ-based systems centered around DC are widely used\cite{Kaufmann2013,Cho2024,Doll2017,Isaev2023} because they exploit the full AWG bandwidth, but are susceptible to IQ amplitude imbalance and LO leakage, which can be mitigated by amplitude calibration and application of DC offsets in the waveform generation.\cite{spindler2016} In contrast, IF-based schemes\cite{Band2018,Doll2017,Yap2015,Subramanya2022} with larger separation from DC became possible with fast wide-bandwidth AWGs. This design scheme enables better filtering of the image side band and LO leakage, which can be further reduced by IQ mixing using two AWG quadrature channels at IF. However, IF-based operation decreases the usable AWG bandwidth for MW pulse generation.\cite{spindler2016,Doll2017,Endeward2023}\\
Together, AWGs and fast wideband digitizers enable a range of novel frequency-swept excitation and detection schemes. Shaped inversion pulses can prepolarize EPR transitions in systems with $S>1/2$, such as Gd(III), for DEER\cite{Doll2015prepol} and ENDOR,\cite{Rogers2023} or act as broadband pump pulses to enhance DEER modulation depth.\cite{Doll2013,Spindler2013,Doll2015,Tait2016} Frequency-swept pulses further enable broadband spin echo detection for Fourier-transform EPR,\cite{Doll2014,Verstraete2022,Spindler2012} including chirped ESEEM,\cite{Segawa2015} broadband SIFTER,\cite{Schps2015} ELDOR-detected or CHEESY-detected NMR,\cite{Wili2018} CHEESY ENDOR,\cite{Stropp2025cheesy} and Mims ENDOR with chirped excitation.\cite{Lenjer2026} In addition, shaped pulses enhance selectivity in Davies ENDOR experiments\cite{Tait2017} and provide improved control over the excitation of photoexcited spin-correlated radical pairs.\cite{Panariti2024} Last but not least, pulse EPR spectrometers can also be used for method development and applications in pulsed dynamic nuclear polarization (DNP) compatible with the magnetic field strength and homogeneity such as materials science and quantum sensing, and the AWG allows for more sophisticated sequences with better offset and microwave inhomogeneity compensation.\cite{Wili2022,Camenisch2024,Nielsen2024,Nielsen2025,Camenisch2026,Niccoli2026,Carvalho2026_longpulsedDNP,Carvalho2026_insitulearning}\\
Exploiting these advances requires precise control of radiofrequency (RF) hardware and a detailed understanding of pulse implementation. This includes calibration and compensation of nonlinearities in RF components and accurate control of phase, amplitude, and timing.\cite{Lowe2024,Rasulov2025,Doll2014,Endeward2023,Spindler2017,Doll2017} Pulse EPR and DNP method development is best supported by spectrometers that offer flexible, programmable pulse shaping and an open architecture, allowing the control interface to be extended when needed. To ensure broad applicability, such systems should also provide high sensitivity, a large dynamic range, and ideally support automated experiments.\\
These criteria guided the development of the spectrometer presented in this work. After outlining the general design principles, we describe the implementation in detail. The MW bridge is characterized using frequency response measurements and spurious signal analysis, and the spectrometer performance is compared with other available instruments. Advanced features, including automated HYSCORE acquisition, chirped-pulse ENDOR, pulsed DNP, and echo-train acquisition for enhanced sensitivity, are demonstrated.

\section{Instrument design}

The goal of this work was to develop a state-of-the-art versatile pulsed EPR \& ENDOR spectrometer operating at X- \& Q-band frequencies as these offer decent compromises of sensitivity, resolution, and accessibility, and hence meet the most common requirements in EPR spectroscopy. In addition to enabling highly sensitive application-oriented experiments, the instrument was designed to provide the flexibility and versatility required for methodological developments, including arbitrary pulse sequence generation and pulse shaping for both MW and RF excitation. Broadband MW pulse generation and wideband signal detection require waveform synthesis and signal digitization at sampling rates of several gigahertz. To fully exploit these capabilities, timing jitter between pulse generation and signal acquisition must be minimized to prevent signal degradation during averaging. Since EPR experiments rely heavily on signal averaging, the system must also support repetition times in the sub-millisecond regime without introducing data transfer bottlenecks, while ensuring reproducible microwave coherence throughout the whole averaging period. This, in turn, requires precise synchronization between all devices.

To meet these requirements, the spectrometer employs separate AWGs for MW and RF pulse generation. Waveforms and sequence instructions are preloaded onto both AWGs prior to the experiment, ensuring reliable operation at short repetition times without interruptions caused by data transfer. The use of dedicated AWGs allows sampling rates to be matched to the respective frequency ranges, with up to 10~GSa/s for MW pulse generation and 2.4~GSa/s or lower for RF pulses. This approach reduces memory requirements while enabling the implementation of arbitrary pulse sequences with sub-nanosecond timing resolution.

The MW bridge consists of a three-stage frequency architecture with pulse generation and signal detection performed at IF (1--2.5~GHz), followed by sequential upconversion to X- and Q-band frequencies. Combined with an appropriate filtering, this design combines a high signal purity for excitation and high sensitivity for detection. The transmission path between traveling wave tube (TWT) amplifiers, the probehead and LNAs was minimized, to reduce MW losses in the waveguides and maximize both excitation power and detection sensitivity. 
Transient echo signals are fully digitized and stored, allowing digital signal processing to be performed in post-processing rather than during acquisition. This significantly increases flexibility in data handling and analysis. The MW AWG, running at 10 GSa/s, allows for a single-sample time resolution of 0.1~ns, meanwhile the detection timing can be adjusted in steps of 0.8~ns. These specifications allow to set static sequence timings, i.e. pulse lengths or delays, with a resolution of 0.1~ns, whereas dynamic sequence parameters, such as detection time steps, can be incremented in steps of 0.8~ns. At the same time, the architecture ensures well-defined repetition times without latency introduced by data transfer, which is particularly important for relaxation measurements.
Spectrometer control is implemented through a user-friendly, script-based interface in MATLAB (MathWorks, Natick, MA, USA), enabling automated experiments and real-time data processing.

\section{Experimental setup \& Implementation}

\begin{figure*}
\includegraphics[width = \textwidth]{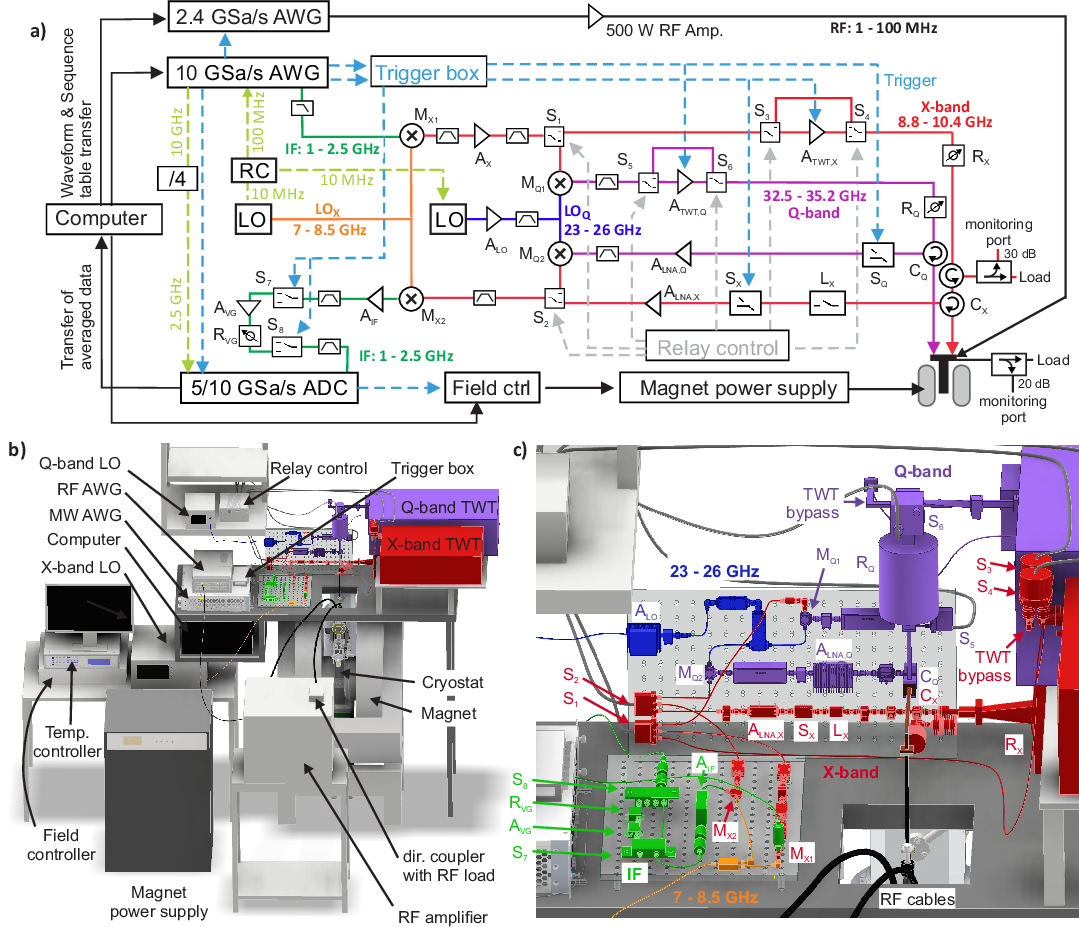}
\caption{\label{fig:spcscheme}a) Schematic overview of the X-/Q-band pulsed spectrometer design including clock and trigger pathways: M$_i$ mixer; S$_i$ relay, switch; A$_i$ TWT, amplifier; R$_i$ attenuator, C$_i$ circulator, L$_i$ limiter, RC external reference clock. Some passive components are omitted for simplicity and can be found in the full scheme the SI (see Fig. \ref{fig:fullscheme}). Rendering of the spectrometer (b) and of the MW bridge (c), with the MW components color-coded according to the scheme in (a).}
\end{figure*}

The spectrometer is based on a modified magnet system (Bruker, Billerica, USA) consisting of a B-E25 electromagnet, an ER~083CS~03 power supply, and an E7003200 field controller equipped with a Hall probe. To enable magnetic fields required for Q-band operation, custom-machined soft-iron pole shoes (23.5~mm thickness, 240~mm diameter) were placed inside the magnet. Temperature-controlled measurements in the range from 1.6 to 300~K are enabled by a cryogen-free variable-temperature EPR cryostat (Cryogenics Ltd., London, UK).
In the following sections, the MW bridge, RF setup, and spectrometer control architecture are described in detail. A complete overview of all MW and RF components is provided in the Supplementary Material (see Fig.~\ref{fig:fullscheme}). In addition, a 3D model of the spectrometer and the spectrometer control software have been made publicly available via Zenodo.\cite{opensourcedata}

Besides the dual X-/Q-band instrument located at ETH Zurich described here, an X-band-only implementation incorporating ENDOR and DNP capabilities has been constructed at Aarhus University. This successful replication demonstrates the transferability of the spectrometer design and its individual subsystems, which is one of the aims of the present work. For comparison, the MW bridge scheme of the Aarhus spectrometer is shown in Fig. \ref{fig:Aarhus_spc}.

\subsection{MW bridge}

The MW bridge comprises three frequency stages (see Fig. \ref{fig:spcscheme}): An intermediate frequency (IF, 1~–~2.5 GHz) for signal generation and detection, and the two target frequency ranges, X-band (8.8~–~10.4 GHz) and Q-band (32.5~–~35.2 GHz). Pulses at IF are generated by a 12 GSa/s AWG (Keysight, Santa Rosa, USA) operated at 10 GSa/s.
At the first upconversion stage, the IF pulses are mixed with a continuous-wave (CW) local oscillator (LO) operating at 7~–~8.5 GHz. This produces an upper sideband at \textit{LO~+~IF} in the X-band frequency range. The unwanted image band at \textit{LO~-~IF}, residual LO leakage, and higher-order mixing products (\textit{LO + 2 IF, 2 LO}, etc.) are suppressed using bandpass filters centered at 9.5 GHz, resulting in a bandwidth usable for experiments of ca. 1 GHz (see Section IV). 
The filtered X-band pulses are subsequently amplified by a preamplifier to reach the required input power for the X-band and Q-band TWTs gated by the AWG. In X-band mode, relay $S_1$ routes the signal to the X-band TWT (117X, Applied Systems Engineering (ASE), Fort Worth, USA), which provides a nominal maximum output power of 1 kW. 
In Q-band mode, relay $S_1$ instead directs the pulses to a second mixing stage, where they are upconverted using a 23–26 GHz LO. This LO is itself preamplified to the required mixer input level. The desired upper sideband at \textit{LO + X-band} is then isolated using a 33-35 GHz bandpass filter, which again suppresses the image band, LO leakage, and spurious mixing products. The Q-band signals are amplified by a 150 W nominal output TWT (187Ka, ASE).
For both frequency bands, the TWTs can be bypassed via relays before and after the amplifiers ($S_3$–$S_6$), enabling low-power \textit{tuning} measurements of the resonator absorption curve (dip). A manual-variable attenuator allows adjustment of the maximum pulse power as a safety feature independent from the AWG-generated pulse amplitude. The MW pulses are then guided via a circulator to the resonator that holds the sample. Essential for maximizing the spectrometer excitation power (without costly upgrades of TWTs or probeheads) is to minimize losses downstream of the TWTs by reducing the transmission path length and limiting the number of intermediate components. The optimized placement of the TWTs in this spectrometer setup (see Fig.~\ref{fig:spcscheme}) results in minimized insertion losses of 4.3 dB in X band and 2.2 dB in Q band and can be further reduced by removing the variable attenuators with respective insertion losses (IL) of 1.1 dB ($R_\mathrm{X}$) and 0.6 dB ($R_\mathrm{Q}$).
Protection of the LNAs, $A_\mathrm{LNA,X}$ and $A_\mathrm{LNA,Q}$, is ensured by fast switches gated using an AWG marker output. The X-band switch has 1.1 dB IL and $\geq$ 60 dB isolation with less than 50 ns switching time, whereas the Q-band switch has $\leq$ 3.5 dB IL, $\geq$70 dB isolation, and $\leq$20 ns switching time. In X band, a reflective PIN diode limiter $L_\mathrm{X}$ (max. 2.2 dB IL) before the switch additionally protects the detection arm against high-power pulses. Reflected power of the MW pulses after excitation is routed via a second circulator into a load and absorbed with a monitoring port in the path to observe the MW pulses. The losses from the top of the probehead to the LNA, that are vital for sensitivity, are 3.7 dB in X band and 4.3 dB in Q band. The Q-band LNA provides an amplification of about 40 dB with a noise figure of 3.1 dB, the X-band LNA provides min. 36 dB gain and with a noise figure of max. 1.3 dB. After amplification, the signals are filtered again using the same bandpass filters as in the excitation path. Pre-mixer filtering reduces noise folding into the detection band, while post-mixer filtering suppresses spurious frequency components introduced by the mixing process.
The intermediate-frequency detection chain provides additional video gain via amplifiers ($A_\mathrm{IF}$, $A_\mathrm{VG}$) and filtering. The video gain (VG) amplifier and the digital step attenuator $R_\mathrm{VG}$ are used to optimize the signal level for the 12-bit digitizer. During pulse transmission, both are bypassed by the fast switches ($S_7$) and ($S_8$), which are driven by the same AWG marker output as the protection switches. This prevents saturation of the amplifier and the digitizer by pulse reflections from the resonator while allowing the reflected pulses to be recorded at a suitable signal level. The combination of VG amplifier $A_\mathrm{VG}$ and digital step attenuator $R_\mathrm{VG}$ enables adjustable overall IF gain from -3.5 to +50.3 dB prior to digitization (see Fig. \ref{fig:VGstage}, values given at 1.5 GHz). 
Finally, the signal is recorded using an ADQ7 digitizer (Teledyne SP Devices, Linköping, Sweden), which supports hardware block averaging via the FWATD firmware option and high-speed PCIe data transfer. The digitizer operates at 10 GSa/s synchronously with the AWG, ensured by the fast sample clock linking these two devices at 2.5 GSa/s (Fig. \ref{fig:spcscheme}a). Optionally, detected samples can be decimated from 10 GSa/s to an effective rate of 5 GSa/s, reducing storage requirements while preserving sensitivity through analog IF filtering prior to digitization.

\subsection{RF setup for ENDOR or DNP}

RF pulses are synthesized with a 750 MHz bandwidth HDAWG (Zurich Instruments, Zurich, Switzerland) operating at 2.4~GSa/s sample rate. The pulses are amplified by a 500~W RF amplifier (AR RF/MW Instrumentation, Souderton, USA) and directed to the RF coils close to the sample inside the resonator cavity\cite{Tschaggelar2009} through an optional diode-circuit designed to suppress amplifier noise in the absence of RF pulses (see Fig. \ref{fig:RFdiodebox}). Frequency profiles of RF coils and RF amplifier are shown in Fig. \ref{fig:RF_characterization}. The RF coil output was connected to a directional coupler terminated with a load, while the −20 dB port was used to monitor the RF pulses on an oscilloscope.\\
For DNP studies that require NMR detection, an Opencore NMR spectrometer\cite{Takeda2008,Takeda2007} is integrated on demand into the EPR setup. The NMR spectrometer is triggered via a marker output from the MW AWG at the start of each pulse sequence, ensuring precise synchronization of the RF pulses generated by the NMR spectrometer with the MW excitation of the electron spins generated by the MW AWG. The Opencore system is connected to both ports of the ENDOR coils of the MD4 resonator via an RF amplifier and a tuning and matching circuit mounted on the probehead RF ports, which was specifically designed for the detection of proton signals at approximately 14 MHz (Fig. \ref{fig:tune_match}).

\subsection{Spectrometer control}

The spectrometer is controlled by a MATLAB-based scripting environment that interfaces with hardware drivers through compiled MATLAB executables (MEX) written in C/C++. The initial software was developed by Andrin Doll for the first generation ultra-wideband (UWB) system in our laboratory \cite{Doll2017,Doll2016thesis} and has here been extended to support RF capabilities and acquisition without lag-time due to data transfer limitations. The central component of this second generation spectrometer remains the Keysight MW AWG running at 10~GSa/s, which generates the MW pulses and provides synchronized triggers and gates for the TWT amplifiers, protection switches, digitizer, and additionally to the HDAWG for RF pulse generation. The LOs and AWGs are synchronized with the 10 MHz reference clock of the X-band LO or via an external reference clock (FRX0100, DS Instruments LLC, Gardnerville, USA). For optimal timing synchronization between excitation and detection, the digitizer is clocked with a 2.5~GHz signal, that is obtained by dividing the MW AWG sample clock output of 10 GHz with a divide-by-4 frequency divider (LBE-1300, Leo Bodnar Electronics Ltd, Towcester, UK). \\
Experiments are defined as MATLAB structures containing the pulse sequence and all experimental parameters, such as magnetic field, shot repetition time, and IF and LO frequencies. Parameter variations including phase cycles are implemented as nested substructures that can be combined hierarchically, enabling pulse sequences of, in principle, arbitrary dimensionality. Once an experiment is launched, the control software automatically performs the following steps:
\begin{enumerate}
    \item Slow hardware components are configured over LAN connections. A relay control board switches the setup between X- and Q-band operation and between \textit{tune} (bypass) and \textit{operate} (TWT) modes. The local oscillator frequencies and amplification in the VG-stage are adjusted, while the magnetic field is controlled through the proprietary Bruker field controller API. If RF pulses are required, a connection to the HDAWG is established.
    
    \item The AWG is prepared for the experiment. A timing matrix for MW pulses and marker outputs (protection switch, VG switch, digitizer, TWT, and RF gates) is generated according to hardware timing constraints, converted to the AWG sampling rate and optimized with respect to the constraints of the individual channels. Where waveforms need to be extended to comply with AWG timing constraints, zero padding is applied to MW or trigger channels to ensure single sample (0.1 ns) digital accuracy. The timing matrix is then translated into an instruction queue containing the time stamp, channel assignment, delay to the next instruction, and an activation flag indicating whether the analog output is active. 
    For instructions with active analog output, waveforms are generated from the channel-specific pulse definitions. For silent outputs, repeatable placeholder waveforms are created and looped to realize the required delays. This approach is particularly important for storing the accurate waiting times between pulse sequences while keeping memory consumption manageable. A sequence table defines how often each waveform is repeated and when the AWG advances to the next waveform. 
    Dynamic pulse sequences are implemented as a series of static sequences, since the linear playback architecture of the Keysight AWG does not support arbitrary jumps within waveform memory without imposing additional playback constraints. Consequently, experiments involving a large number of dynamic variables consume a substantial fraction of the available 2~GSa waveform memory per channel, or may reach the sequencer instruction set limit of $2^{19}$. Finally, the complete set of waveforms and the corresponding sequencer instruction table are transferred to the MW AWG.
    
    \item If RF pulses are included, the HDAWG is programmed with dedicated RF waveforms together with the corresponding sequencer instruction list, which implements the required RF pulse sequences and repetition cycles. Since the HDAWG is triggered only once at the beginning of every pulse sequence that contains RF pulses, new waveforms are generated and stored for every change in the RF pulse variables (delays, pulse lengths, frequency, amplitude, shape). With the HDAWG dedicated for RF, waveform memory limitations are less critical than for the MW AWG, since delays between RF pulses can be realized through appropriate sequencer commands without requiring placeholder waveforms to be stored in memory. RF pulse phases are defined in the laboratory frame by default but can be expressed in the rotating frame when a rotating-frame frequency is supplied (see Appendix \ref{app:Rfpulsegen}). The current implementation of stochastic ENDOR excitation requires updated RF frequency vectors for consecutive experiments, causing several seconds of overhead time between scans and higher data storage demands, as averaging is only possible during post-processing.
    
    \item The digitizer is initialized in a background thread using a memory-mapped buffer for fast data transfer. Acquisition parameters are transferred to the digitizer, and optional sample skipping can be activated to reduce the effective sampling rate from the maximum of 10 GSa/s when desired.
    
    \item Once acquisition buffers are ready, the experiment starts: The background acquisition process starts the MW AWG. The AWG outputs the pulse sequence together with all gates, while the digitizer performs onboard averaging of shots and, optionally, phase cycles. For magnetic field-swept experiments, the digitizer triggers the field controller and inserts settling delays automatically. Data acquisition and transfer to the computer are handled in a separate thread from data saving after each scan, enabling continuous acquisition without time overhead between scans. After initialization, the RF AWG and the digitizer operate based on trigger signals from the MW AWG with no feedback path from the digitizer. This architecture enables continuous acquisition by eliminating delays associated with digitizer data transfer. However, it makes a continuous, uninterrupted trigger stream as present in our design - without any missing triggers - critical for maintaining synchronization between pulse generation and signal detection. Because acquisition is managed in a background process, data can be accessed and analyzed during ongoing measurements. Further data of finished scans is saved automatically without delaying the subsequent scan.
\end{enumerate}

\subsection{Parameters for EPR experiments}\label{subsec:exppar}

The spectrometer was equipped with a MS3 split-ring resonator (Bruker) or with a home-built ENDOR resonator\cite{Tschaggelar2009} for 3~mm sample tubes for experiments in X band and in Q band, respectively. Tuning profiles, transient 2-pulse echo experiments, nutation measurements, and sensitivity analyses were performed on a 2~kGy $\gamma$-irradiated quartz sample (Herasil) at 100~K in X band and 80~K in Q band using 10~GSa/s sampling rate. Tuning profiles were acquired using an 800~MHz chirp pulse (1.1-1.9~GHz AWG output) in TWT-bypass mode with sufficient attenuation to avoid saturation of the low-noise amplifiers.
The transient 2-pulse echo experiment employed a $\pi/2$ – $\tau$ - $\pi$ – $\tau$ - echo pulse sequence (timing 16 - 420 - 32~ns) without phase cycling and was detected at 34.39 GHz and 1227.8~mT. Nutation measurements used a $t_P$ – 2.5~\textmu s – $\pi/2$ – $\tau$ - $\pi$ – $\tau$ - echo sequence incrementing $t_P$ with 16/32~ns pulses for $\pi/2$ and $\pi$, respectively, $\tau =  1$~\textmu s and 2-step phase cycling at 9.44~GHz and 34.39~GHz, respectively. Sensitivity was benchmarked against a commercial Bruker E680 X-/W-band spectrometer in X band, and against the first generation home-built EPR spectrometer as well as a commercial Bruker E580 system by transferring the MS3 (X-band) or homebuilt ENDOR (Q-band) resonators without changing resonator coupling or sample positioning (see Appendix \ref{sec:spc} for the details on spectrometers). Sample temperature calibration was verified by matching Herasil $T_1$ relaxation using inversion recovery (IR) traces. Signal-to-noise ratios (SNR) were determined in two ways from Hahn echo experiments using 48/96~ns pulses with $\tau = 1~\upmu$s: First, the SNR of transients after phase cycling with shots from 1 to up to 10000 was determined by dividing the echo maximum by the baseline noise (standard deviation) around the echo (\textit{transient SNR}). Second, the \textit{EDFS SNR} was obtained from the maximum box-car integrated echo intensity divided by off-resonance baseline noise in a field sweep with one shot.\\
All other experiments were carried out on a 40~$\upmu$L $^{63}$Cu-labeled ScoI$\cdot$Cu$^{2+}$ protein sample (580~$\upmu$M), prepared according to Canonica et al.\cite{Canonica2019} Automated HYSCORE measurements were tested at 20~K and 9.111~GHz with a 10~GSa/s sampling rate. User-defined inputs were limited to the resonator type (MS3) and approximate dip frequency, the maximum total runtime (3.5~days), and the magnetic field positions (313.3 and 328.1~mT) as well as the number of $\tau$ values (3) for the HYSCORE measurements; all remaining parameters, including  $\tau$ value selection, were optimized automatically.
Q-band ENDOR and echo-train experiments were performed at 15~K and 34.095~GHz using a 12~ms shot repetition time and a 5~GSa/s sampling rate. The CHEESY ENDOR spectrum at 1199~mT was recorded with a 100~ns Gaussian inversion pulse, a 400~kHz chirp RF pulse (80~$\upmu$s pulse length, 200~ns quarter-sine shaped edges), and a 400~MHz chirp echo detection sequence using the Kunz-Böhlen-Bodenhausen scheme.\cite{Kunz1986,Bohlen1993} The MW chirp pulses (300/150~ns) with quarter-sine shaped edges and a pulse spacing of $\tau = 800$~ns (measured between the start times of the pulses) were applied with a variable sweep rate to compensate for the transfer function of the excitation arm, including the resonator, as described by Doll et al.\cite{Doll2013} A 2-step phase cycle was applied to the first MW chirp pulse to remove the DC offset, and RF frequencies were sampled non-uniformly with 0.2~MHz resolution in the $^1$H/$^{14}$N regions and 0.4~MHz elsewhere.
The echo-train-detected field spectrum sweep was obtained using a $\pi/2 - \tau - [\pi_\mathrm{even} - 2\tau - \pi_\mathrm{odd} - 2\tau]_{10}$ pulse-train sequence with $\tau = 600$~ns and 16/32~ns pulses. 4-step phase-cycling (see Table \ref{tab:pc}) was applied and 50 shots were averaged at each point. The full echo train was digitized, digitally downconverted, and the 20 echoes were individually integrated. For SNR statistics, the experiment was repeated 200 times at three magnetic field positions with 5 shots and 1 scan each (1110, 1160, 1193 mT). For each echo train, a cumulative echo integral, $I_{\mathrm{cum,}n} = \sum_{i = 1}^n I_\mathrm{i}$ was calculated from the individual echo integrals $I_\mathrm{i}$. For the EDFS, $I_{\mathrm{cum,}n}$ was evaluated as a function of magnetic field, whereas for the transient analysis it was evaluated over the 200 repetitions. The EDFS SNR as a function of the number of integrated echoes $n$ was determined from the maximum of $I_{\mathrm{cum,}n}$ in the magnetic field sweep divided by the off-resonance baseline noise. The transient integrated SNR was obtained from the mean of $I_{\mathrm{cum,}n}$ divided by its standard deviation across the 200 repetitions.

\begin{table}
\caption{\label{tab:pc} 4-step phase cycling employed in echo train acquisition. Relative phases are defined only within each column.}
\begin{ruledtabular}
\begin{tabular}{cccccccc}
Step & $\pi/2$ & $\pi_\mathrm{even}$ & $\pi_\mathrm{odd}$ & Detection\\
\hline
1 & 0 & 0 & $\pi$ & +1\\
2 & $\pi$ & 0 & $\pi$ & -1\\
3 & 0 &  $\pi$ & 0  & +1\\
4 & $\pi$ & $\pi$ & 0 & -1\\
\end{tabular}
\end{ruledtabular}
\end{table}

\section{MW Characteristics}

\begin{figure*}
\includegraphics[width = \textwidth]{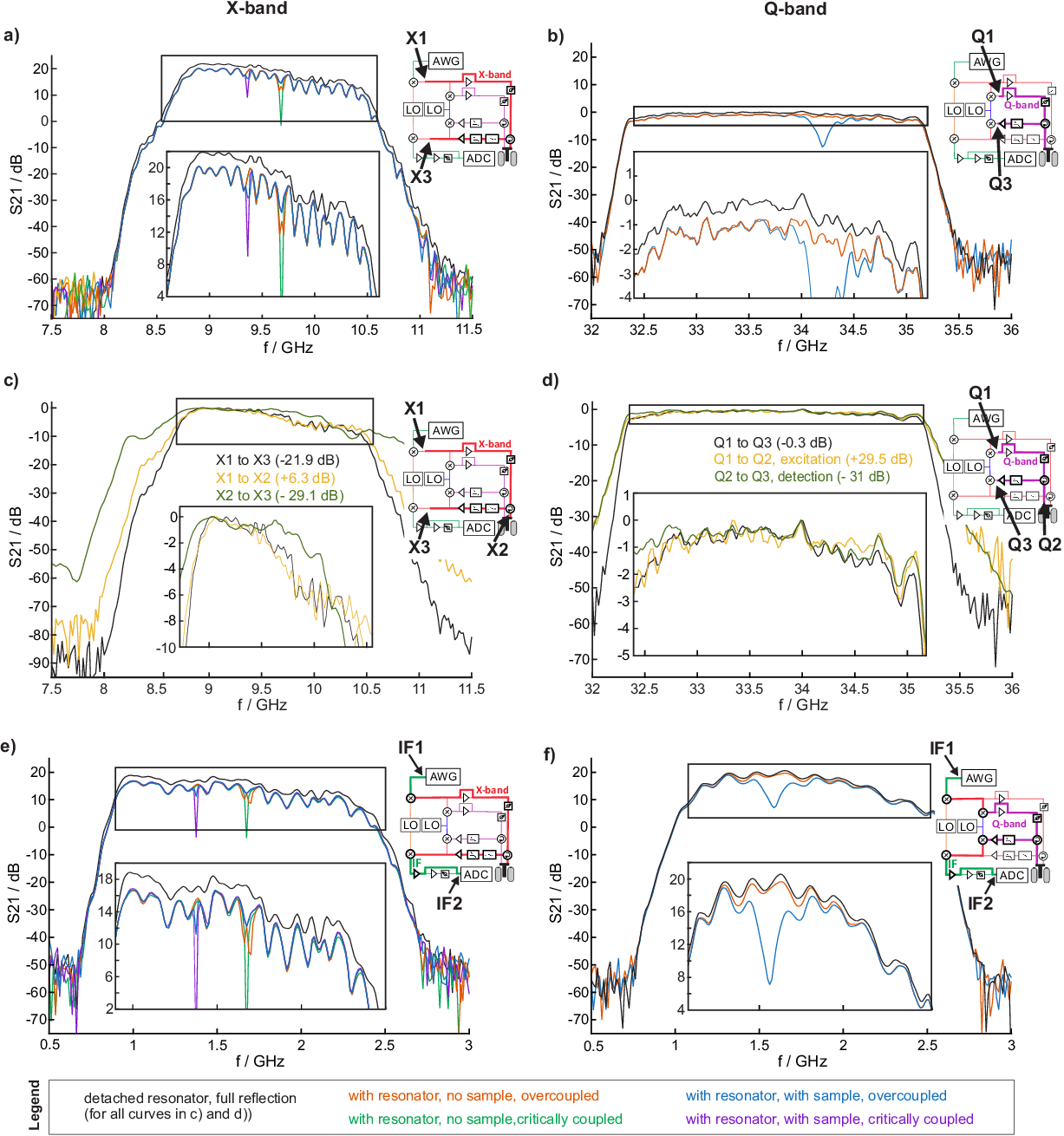}
\caption{\label{fig:freqresonse} Frequency response ($S_{21}$ measurements, see Appendix \ref{sec:RFtestequipment}) of the MW bridge: X-band (a) and Q-band (b) sections; isolated excitation and detection paths for the X-band (c) and Q-band (d) branches; and the complete signal path between the IF stage and the resonator for X band with an LO frequency of 8 GHz (e) and Q band with LO frequencies of 7.6 and 25 GHz (f). For all measurements except in (e), the variable attenuators $R_X$ and $R_Q$ were set to 20 dB to prevent amplifier saturation (in (e) the attenuation was set to 40 dB). For panels (c) and (d), the traces were vertically offset (by the values given in dB) to facilitate comparison.}
\end{figure*}

The MW bridge is a key component of the spectrometer determining the performance and reliability of EPR measurements. An ideal bridge should provide a flat frequency response across the excitation and detection bandwidth, suppress spurious mixing products from up- and downconversion, provide a sufficiently low dead-time and minimize insertion losses and MW reflections to preserve excitation power and signal fidelity, thus ensuring high sensitivity and dynamic range.\\
Figure \ref{fig:freqresonse} shows the frequency response of different sections of the MW bridge. The X-band branch exhibits a bandwidth from 8.8 to 10.4 GHz, which is defined by the employed bandpass filters (Fig.~\ref{fig:freqresonse}a). In full reflection, i.e., without a resonator connected (black trace), the frequency response of the X-band bridge shows a gradual decrease from 22 dB at 9 GHz to 14 dB at 10.5 GHz. Additional measurements (not shown) revealed that most of this decrease in the $S_{21}$ response originates from the X-band bypass, where insertion losses exceeded the average specified values of the components at higher frequencies. Introducing the MS3 resonator into the measurement results in an additional insertion loss of approximately 2 dB and frequency-dependent variations of up to 5 dB, which are attributed to MW reflections within the probehead. For critical coupling, the resonator dip is clearly visible both without (turquoise) and with an inserted sample (violet). In the overcoupled regime, however, the dip becomes indistinguishable from the probehead reflections (orange and blue traces). Consequently, similar to commercial systems, for low Q values the tuning profile (Fig.~\ref{fig:tune_nut}a) does not exhibit a distinct dip for the MS3 resonator under overcoupled conditions in the magnitude of the response. The relative phase inversion of the response provides notably increased contrast and reveals the resonator dip, also at low Q values.\\
The Q-band bridge exhibits a largely flat frequency response, with only $\sim$2 dB variation between 32.6 and 35.0 GHz within the band defined by the bandpass filters (black curve in Fig.~\ref{fig:freqresonse}b). The Q-band resonator introduces an additional 1~dB loss but, unlike the X-band case, does not produce significant reflections, resulting in a clearly observable dip even under overcoupled conditions (blue trace in Fig. \ref{fig:freqresonse}b). \\
The excitation and detection arms show similar frequency responses (Fig.~\ref{fig:freqresonse}c,d), as expected given the identical filter architecture in both arms. The X-band detection arm provides a gain of 29.1~dB and remains essentially flat between 9–10~GHz (green trace in Fig.~\ref{fig:freqresonse}c), matching the typical operating range of commercial resonators (MS3: 9.1-9.5~GHz, MD4: $\sim$9.8~GHz). In Q band, the detection arm delivers $\sim$31~dB gain with a flat response across 32.6-35.0~GHz (green trace in Fig.~\ref{fig:freqresonse}d).\\
Figures~\ref{fig:freqresonse}e and f include the IF section of the bridge, incorporating mixer and IF-filter contributions. While the X-band response retains a similar curvature and gradually decreases toward higher frequencies (Fig.~\ref{fig:freqresonse}e), the Q-band IF response shows a maximum around 1.5~GHz and decreases toward both lower and higher frequencies, likely due to the two-stage up- and downconversion scheme. Overall, both bands indicate optimal sensitivity near an IF of 1.5~GHz. Defining the effective operating range as the bandwidth within 6 dB of the maximum response yields effective usable IF bands of 0.9-1.9~GHz for X-band and 1.2-2.1~GHz for Q-band, which may vary slightly depending on the chosen LO frequencies.\\
Spectral analysis provides insights into signal purity and dynamic range by quantifying suppression of spurious mixing products from up- and downconversion, which may compromise precise spin excitation and control, especially if spurs are close to the resonance frequency of the resonator.\cite{Doll2017,Doll2015prepol,Doll2015,Kaufmann2013} Figure \ref{fig:FESK30_up} shows excitation signals at the resonator position across the full operating bandwidth (8.8 - 10 GHz \& 32.6 - 35.0 GHz), using different AWG and LO frequencies. Outside these ranges, bandpass filters effectively suppress higher-order harmonics from the upconversion chain. In X band, under typical operating conditions, spurious signals are below −50~dBc (often $\leq - 60$~dBc) showing a decent dynamic range of the MW bridge. Exceptions with reduced dynamic range are only found near the IF band edges or when using a high LO frequency. In the latter extreme case, LO leakage through the mixer is insufficiently filtered and becomes the dominant spur limiting dynamic range (see Fig.~\ref{fig:FESK30_up}). Unlike harmonic contributions, this leakage is independent of AWG power, can be comparable to weak signals, and persists during detection. Since the high-frequency X-band LO (8.4~GHz) is only required for frequencies above 10 GHz, measurements below 10 GHz are not affected by this spurious frequency. In Q band, the three-stage filtering scheme efficiently suppresses spurs, including LO leakage. Only for lower AWG frequencies, ca. $\leq$1.1 GHz, higher-order harmonics at $\sim$ -40~dBc may arise; hence we operate experiments above this lower limit.\\
The symmetric frequency conversion scheme employed in both the excitation and detection paths requires signal digitization at IF. In this configuration, effective suppression of spurious frequency components generated during downconversion, using appropriate filters, is essential for achieving sensitive and reliable detection while preventing the introduction of spectral artifacts. \cite{Doll2017,Wili2018} Clean IF signals from the detection chain are observed down to −50~dBc in X band and −55~dBc in Q band for IFs between 1.1 and 1.9~GHz, which provides 800~MHz of spur-free detection bandwidth for advanced EPR experiments (see Fig. \ref{fig:FESK30_down}). \\

\section{Spectrometer Operation and Performance}

\begin{figure*}
\includegraphics[width = \textwidth]{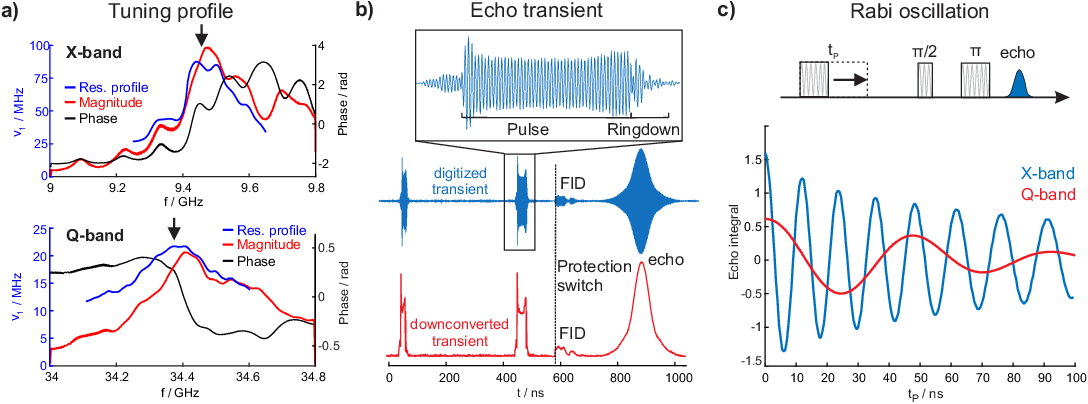}
\caption{\label{fig:tune_nut}Spectrometer setup using $\gamma$-irradiated Herasil. a) Tuning profiles for the X-band and Q-band overcoupled resonators obtained from the difference between digitized and downconverted transients of 800 MHz chirp pulses bypassing the TWT, with and without the sample. The resonator dip appears as an absorption peak in the magnitude (red) and a relative phase change (black). In X band, reflections from the MS3 resonator (cf. Fig. \ref{fig:freqresonse}) complicate localization of the dip. The resonator profiles (blue), obtained from on-resonance frequency-stepped nutation experiments, show similar dip center frequencies (arrow) as the tuning profiles. b) Transient signal of a 2-pulse echo sequence in Q band: digitized at the intermediate frequency (blue) and downconverted to DC (red). c) Nutation experiment with full MW power in X~band (1~kW) and in Q~band (150~W) mode leading to a $\nu_1$ of 83 and 21~MHz, respectively, in the center of the dip.}
\end{figure*}

\begin{table*}
\caption{\label{tab:spc_comparison} Comparison of EPR spectrometer excitation power and sensitivity using a $\gamma$-irradiated Herasil sample (2~kGy) at 100~K with an MS3 resonator ($f_\mathrm{center} = 9.44$~GHz, $Q = 63$) for X~band and at 80~K with a home-built ENDOR resonator ($f_\mathrm{center} = 34.39$~GHz, $Q = 108$) for Q~band.  The SNR values are obtained as described in section \ref{subsec:exppar} for a 48 - 1000 - 96 ns Hahn echo sequence with 2-step phase cycling and 10 shots (1000 ns boxcar integration window in X band, 400 ns in Q band for EDFS); the corresponding echo transients and field sweep spectra can be found in Figs. \ref{fig:transient_fft_Xband}, \ref{fig:transient_fft_Qband} and \ref{fig:Bsweep_EDFS}. Information on the spectrometers can be found in Appendix \ref{sec:spc}.}
\begin{ruledtabular}
\begin{tabular}{ccccccccc}
\multirow{2}{*}{Spectrometer} & \multirow{2}{*}{Frequency} & Construction & $P_\mathrm{TWT}$\footnotemark[1] & $\nu_1$ & SNR & SNR & SNR\\
  & & year & / W  &  / MHz &(transient, raw) & (transient, 200 MHz) & (EDFS)\\
\hline
This work & X-band &2021 - 2025 & 1883 &  83 & 54 & 99 & 147 \\
Bruker E680 & X-band & 2000 - 2002 & 1445 & 79 & &  86 & 67\\
\hline
This work & Q-band & 2021 - 2025 & 186 &  21 & 168 & 315 & 996 \\
UWB \cite{Doll2017,Doll2016thesis} & Q-band & 2013 - 2017 & 200 &  31 & 95 & 181 & 968 \\
Bruker E580 & Q-band & 2008 &  188 &  17 & & 344 & 1070 \\
\end{tabular}
\end{ruledtabular}
\footnotetext[1]{Optimized TWT output power as measured in the final test summary during installation}
\end{table*}

As evident from the frequency responses in Fig.~\ref{fig:freqresonse}, pulse spectrometers benefit from real-time observation of the resonator frequency response during sample insertion and coupling adjustment. This is generally important for MW resonators used in EPR spectroscopy, particularly for Q-band resonators with oversized sample access, where the resonance frequency is highly sensitive to the sample's dielectric properties, volume, position, and sample tube dimensions. Consequently, the MW frequency must be adjusted for each sample. The spectrometer allows for the rapid acquisition of tuning profiles in TWT-bypass mode by digitizing the reflected signal of a 800~MHz chirp pulse centered around the expected dip frequency (Fig. \ref{fig:tune_nut}a), as similarly performed by Tseitlin et al.\cite{Tseitlin2014}  Applying an envelope function to the digitized transient yields the curves shown in Fig.~\ref{fig:tuning_SI}. The resonator dip is most clearly visualized by subtracting a background trace recorded for the empty resonator (or under full reflection without a resonator) from the measurement with the inserted sample. While reflections within the MS3 probehead reduce the quality of the X-band magnitude tuning profile, especially under overcoupled conditions, the steep phase change still reveals the dip under these conditions. The Q-band resonator dip is clearly resolved in both magnitude and phase signals (Fig. \ref{fig:tune_nut}a). Continuous repetition and display of the chirp experiment enables real-time tuning, facilitating fast identification and adjustment of the dip frequency. \\

After the MW frequency is adjusted, the spectrometer is switched to \textit{operate} mode, reinserting the TWT into the MW pathway. Figure \ref{fig:tune_nut}b shows a representative Hahn echo transient acquired without phase cycling before and after digital downconversion. Resonator ring-down appears as spikes at the pulse edges, and for the Herasil sample a weak free induction decay (FID) becomes visible after closing the protection switch at approximately 600~ns. Since the complete digitized transient signal is stored, the integration or FT method can be selected during post-processing. Typical processing steps include Hilbert transformation for phase determination, digital filtering, phasing, and either fast Fourier transform (FFT) or integration using matched or boxcar filters.  \\
Rabi oscillations (Fig. \ref{fig:tune_nut}c) measured on Herasil with the first pulse at full power yielded a maximum $\nu_1$ of 83 MHz in X band, which is comparable to $\nu_1$ obtained on a Bruker spectrometer (see Table \ref{tab:spc_comparison}). $\nu_1$ can be increased by reducing losses of the transmission path between the X-band TWT amplifier and the probehead (3.7~dB). This can be achieved by removing the main attenuator, which contributes 1.1~dB of insertion loss, and by shortening the coaxial cable connecting these components (see Fig.~\ref{fig:spcscheme}). The Q-band nutation frequency of 21~MHz (71~W MW power at the top of the probehead) exceeds that of the commercial Bruker E580 system but stays below that of our UWB spectrometer (Table~\ref{tab:spc_comparison}), despite all systems employing nominally the same TWT model. The differences are attributed to variations in actual TWT output power and MW transmission losses between the amplifier and resonator. In the present setup, in Q band the measured loss between TWT and resonator amounted to 2.2~dB and can be further reduced by replacing the variable attenuator (0.6~dB IL) after the TWT by a copper waveguide. Even without this modification, the available MW power supports 24~ns $\pi$ pulses with the home-built ENDOR resonator\cite{Tschaggelar2009} and $\pi$ pulse lengths down to 10 ns for resonators with oversized sample access (3 mm) without RF coils.

Sensitivity measurements on $\gamma$-irradiated Herasil demonstrate that the present spectrometer performs competitively with other available instruments at both X- and Q-band frequencies (Table~\ref{tab:spc_comparison}). SNRs were determined from both phase-cycled echo transients and echo-detected field sweep (EDFS) spectra. Based on the raw digitized transients (see Table~\ref{tab:spc_comparison}, column SNR (transient, raw)), the present setup appears to achieve approximately half the SNR in both frequency bands compared to the commercial Bruker spectrometers currently at ETH. Note, while we list resonators with measured $Q$-values used in the SNR measurements, contemporary commercial EPR spectrometers tend to feature a certain instrument-to-instrument variability, hence the stated values show trends. However, the SNR difference is largely attributed to the additional analog 200~MHz filtering used in the Bruker systems. After applying an equivalent 200~MHz digital filter during post-processing, the sensitivity of the present setup becomes comparable to the commercial instruments, whereas the first generation UWB spectrometer exhibited a noticeably lower SNR. This lower SNR is attributed to the absence of bandpass filters prior to downconversion, resulting in additional noise contributions folded into the detection band (see Fig. \ref{fig:transient_fft_Qband}).\cite{Doll2016thesis} The X-band field-sweep SNR of the present setup exceeds that of the Bruker system by approximately a factor of two due to baseline artifacts and drift in the commercial instrument (see Fig. \ref{fig:Bsweep_EDFS}). For Q-band measurements, the UWB system becomes similar in SNR compared to the other systems when the SNR is evaluated from Q-band echo-detected EPR spectra rather than from transient echo measurements. \\
The Herasil echo was also measured as a function of echo averages (numbers of shots), see Fig. \ref{fig:snrvsshots}. The extracted SNR exhibits a linear dependence on $\sqrt{\mathrm{shots}}$ at both frequencies up to the maximum investigated shot counts of 5000 at X-band and 10000 at Q-band. This demonstrates that phase coherence is maintained over acquisition times of several minutes for a single data point. Also note that the spectrometer dead time is similar to that of commercial instruments, with ca. 100 ns, as this stems from the resonator $Q$-factor and the switching time of the receiver protection, where we use standard fast PIN diode switches. Overall, the comparison demonstrates that the present spectrometer achieves sensitivities comparable to commercial systems while offering substantially greater bandwidth and experimental flexibility through its home-built architecture and dual AWG capabilities.

\section{Advanced spectrometer features}

\subsection{Automation showcased for X-band HYSCORE}

\begin{figure*}
\includegraphics[width = \textwidth]{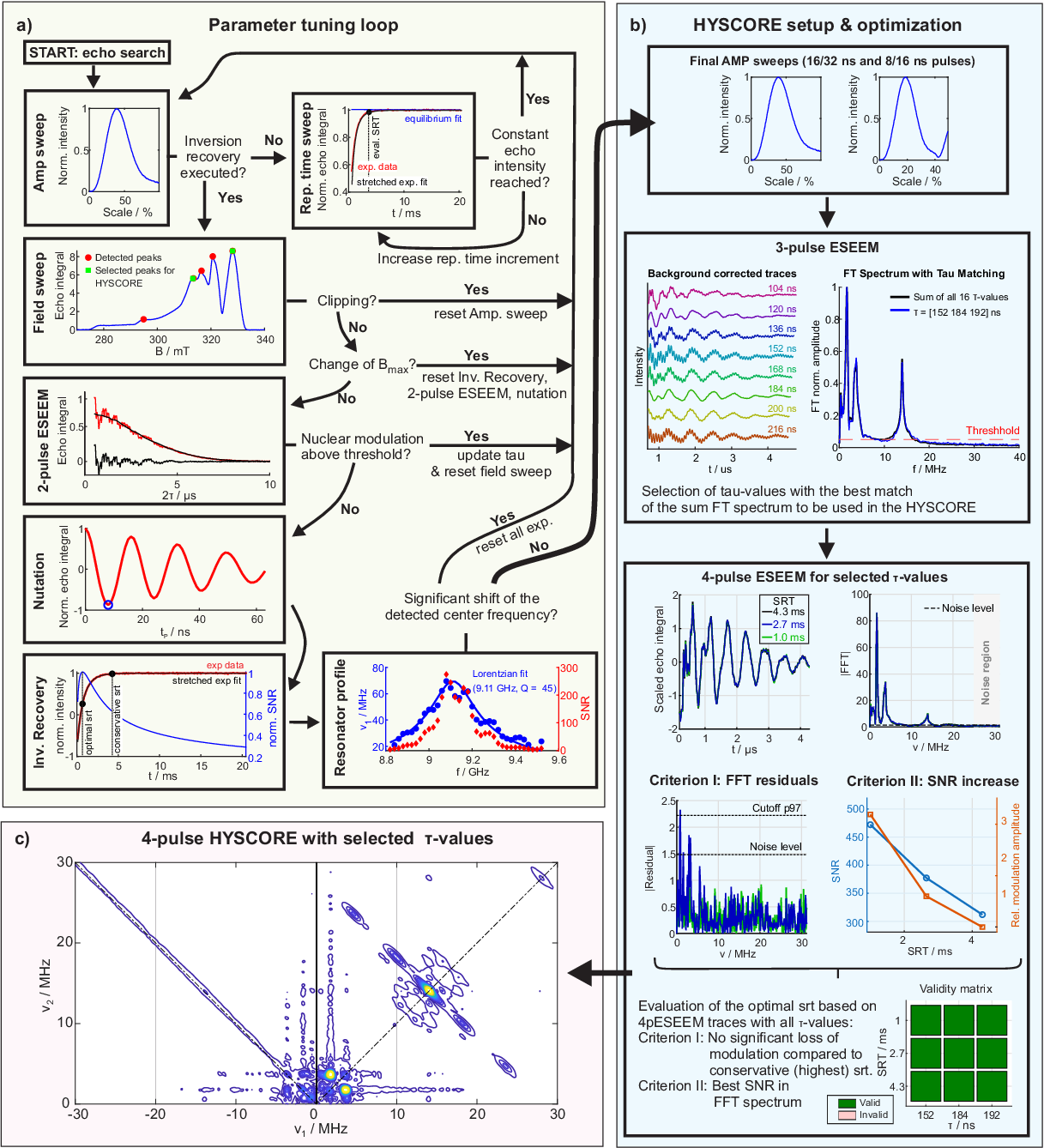}
\caption{\label{fig:autoHYSCORE} Flowchart of the \textit{autoHYSCORE} protocol with experimental results obtained on $^{63}$Cu-labeled ScoI$\cdot$Cu$^{2+}$ at 20~K in X~band. The procedure consists of three blocks: a) parameter tuning loop, including optimization of the shot repetition time (SRT), pulse amplitudes, MW frequency, and magnetic field positions for HYSCORE measurements. Whenever a parameter is updated, all dependent experiments are repeated as required. b) HYSCORE setup and optimization, including determination of suitable $\tau$ values from a series of 3-pulse ESEEM experiments and selection of the optimal SRT based on modulation depth and SNR in 4-pulse ESEEM measurements. c) Automated acquisition of the 4-pulse HYSCORE spectrum using the selected $\tau$-values at 328.1 mT (see SI Fig. \ref{fig:HYSCORE2ndBpos} for the spectrum at 313.3 mT). A standardized report with all experimental parameters and results of steps a) and b) is saved along with the raw data.}
\end{figure*}

The MATLAB-based spectrometer control enables straightforward automation of EPR experiments. Most pulse EPR experiments, such as HYSCORE and ENDOR, require similar setup procedures independent of the sample. These procedures are often time-consuming and rely on experienced operators. Automation not only reduces operator dependence, but also improves the robustness, reproducibility, and transparency of the setup process. Previous automation efforts focused mainly on optimizing (shaped) pulse parameters (amplitude, duration, phase offset, and bandwidth) and Hahn echo phase correction on commercial Bruker spectrometers. \cite{Goodwin2018,Verstraete2022} More recently, Karas et al. introduced \textit{autoDEER}, a Python-based software for automated nitroxide DEER measurements compatible with both commercial and our home-built spectrometers. \cite{Karas2026} With the MATLAB-based interface, we implemented \textit{autoHYSCORE}, an automation protocol that runs setup experiments from initial echo search to HYSCORE acquisition on our home-built spectrometer. \textit{autoHYSCORE} features both a "black-box" approach, requiring only minimal user input, and a possibility for experienced users to specify all parameters such as $\tau$ values, shot repetition times, and magnetic field sweep settings in advance. \\
To start a measurement, the operator inserts the sample, cools the probehead to the target temperature, and launches \textit{autoHYSCORE}. As shown in Fig.~\ref{fig:autoHYSCORE}, the workflow consists of three stages: (1) parameter optimization, (2) HYSCORE setup, and (3) HYSCORE acquisition. The current implementation is designed for 4-pulse HYSCORE, but can be readily adapted to other pulse EPR techniques.

\subsubsection{Parameter tuning loop}
This first block of \textit{autoHYSCORE}, which is sketched in Fig. \ref{fig:autoHYSCORE}a, performs the initial setup required for hyperfine experiments such as HYSCORE, ENDOR, and ELDOR-detected NMR. A coarse EDFS spectrum is first recorded at the supplied resonator frequency to locate a magnetic field position with echo intensity, which is then used to optimize the $\pi/2$ and $\pi$ pulse amplitudes. The shot repetition time (SRT) is determined from a Hahn echo repetition time sweep and automatically repeated with larger SRT increments if no equilibrium plateau is reached. Using the optimized parameters, a refined EDFS spectrum is recorded and field values at the spectral maxima are stored as candidate positions for HYSCORE measurements.\\
The quality of the field sweep spectrum is verified by a 2-pulse ESEEM (2pESEEM) experiment. If excessive nuclear modulation is observed, the $\tau$ value is increased until the modulation relative to the absolute signal intensity is below a defined threshold and the EDFS experiment is repeated with the larger $\tau$ value. Nutation and inversion recovery experiments are performed to obtain the maximum $\nu_1$ and to refine the SRT from the repetition time sweep. Finally, the resonator profile is determined from nutation experiments at different MW frequencies, yielding the resonator center frequency and $Q$ value. If a significant shift of the MW frequency is detected, the tuning loop is repeated at the updated MW frequency. For the ScoI$\cdot$Cu$^{2+}$ sample the complete parameter tuning loop took 63 minutes (mostly due to field sweeps), which is faster than a manual setup by an experienced operator. The modular protocol can also be extended in the future to include automated temperature optimization in this first loop.

\subsubsection{HYSCORE setup and optimization}

After the general parameter optimization loop, dedicated HYSCORE setup experiments are performed (see Fig. \ref{fig:autoHYSCORE}b). First, the amplitudes for all pulses are optimized. The protection switch gate is then shortened stepwise while monitoring an off-field 3-pulse ESEEM experiment for ringing artifacts. This procedure enables access to smaller $\tau$ values. For the MS3 resonator the minimal accessible $\tau$ value is currently 104~ns, limited by the switching time of the protection and VG switches.\\
Next, 3-pulse ESEEM traces are recorded for 16 $\tau$ values. After background correction and Fourier transformation, suitable $\tau$ values for HYSCORE are selected using a custom greedy matching algorithm. A reference spectrum is constructed from the summed spectra and masked to exclude noise-dominated frequency regions. The $\tau$ values, three values by default, are then selected iteratively using a scoring function that compares the reference spectrum with the cumulative spectrum of already selected traces plus a candidate trace. Two scoring strategies are implemented: (a) a least-squares error computed over the full masked spectrum and (b) a weighted sum of cross-correlation coefficients evaluated within automatically detected peak regions. While approach (a) is straightforward and computationally efficient, approach (b) reduces bias from dominant features such as the proton matrix peak and emphasizes broader structurally relevant spectral peaks. These two metrics are example choices that have both yielded good results. In general, the selection framework is flexible and can be extended to incorporate alternative scoring functions, or a complete search over all $\tau$ combinations to further optimize reconstruction quality, as well as including more advanced ESEEM sequences.\\
To optimize experimental sensitivity, 4-pulse ESEEM traces are acquired at different SRTs. For each selected $\tau$ value, three SRT values are tested: a conservative value corresponding to 98.5 \% echo recovery, the predicted optimum from inversion recovery, and an intermediate value. The SRT yielding the best SNR without significant loss of modulation frequencies is selected for the HYSCORE experiment. The required number of shots is then determined either from a predefined measurement time or by stopping once a target SNR is reached. \\
The automated setup makes parameter selection reproducible and user-independent. Although this optimization step required 75 min, the improved sensitivity compensates for the additional setup time. This unsupervised approach is easily extendable to more advanced HYSCORE variants such as matched\cite{Jeschke1998}/SMART\cite{Liesum2001}, DONUT\cite{Goldfarb2000}, or 6-pulse\cite{Kasumaj2008} HYSCORE, where automated setup and optimization becomes even more beneficial due to the increased number of experimental parameters.

\subsubsection{HYSCORE acquisition, processing and reporting}
The 4-pulse HYSCORE spectra of $^{63}$Cu-labeled ScoI$\cdot$Cu$^{2+}$ (Fig. \ref{fig:autoHYSCORE}c) at the two selected magnetic field positions were recorded by acquiring and storing a separate trace for each $T_2$-value, since the number of waveforms for the full 2D experiment typically exceeds the memory of the AWG. The data was processed in Hyscorean\cite{FabregasIbanez2019}, which provides a GUI-based interface for loading transients stored in Matlab binary .mat-files and offers options for integration and phase correction. For long-term data storage, a possible limitation of storing full transients is large data volumes: a HYSCORE dataset with 3 $\tau$ values, 256 × 256 points, and a transient length of 192 ns (1920 points at 10~GSa/s) requires approximately 1~GB of disk space, which can slow down initial data processing until integration is performed, leaving a dataset size of ca. 1~MB.\\
The final $\tau$-averaged HYSCORE spectrum at 328.1~mT shows features corresponding to two sets of mostly isotropic proton hyperfine couplings of different strengths, nitrogen signals near the exact cancellation regime, as well as combination peaks from matrix protons and nitrogen. A comprehensive report can be generated for both the parameter optimization steps (Fig.~\ref{fig:autoHYSCORE}a,b) and the HYSCORE processing results, providing a clear overview, facilitating comparison with other spectra and global simulation to determine spin Hamiltonian parameters.

\subsection{Enhancing ENDOR sensitivity with chirp pulses}

\begin{figure}
\includegraphics[width = 0.45\textwidth]{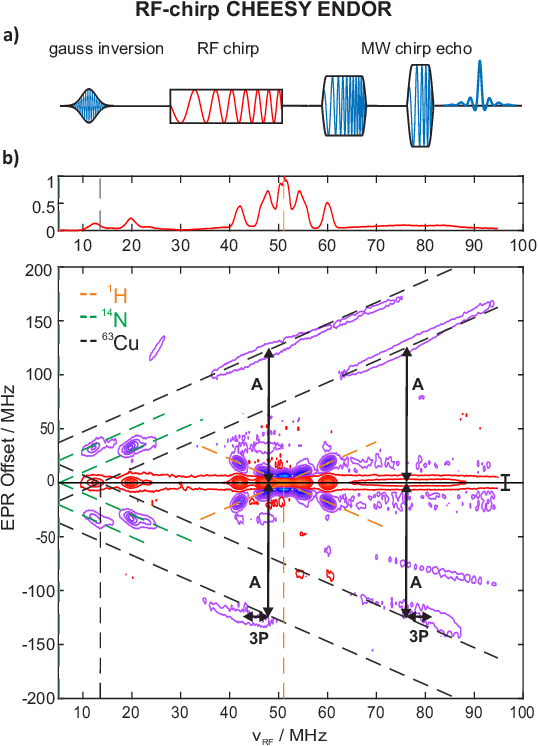}
\caption{\label{fig:Qband1}a) CHEESY ENDOR sequence with chirp MW and RF excitation. b) CHEESY ENDOR spectrum of $^{63}$Cu-labeled ScoI$\cdot$Cu$^{2+}$ detected at 1199 mT with 800 kHz chirp RF excitation and 400 MHz chirp echo detection. Larmor frequencies of detected nuclei and their calculated side hole ridges based on their hyperfine coupling are indicated by dashed lines. The spectrum on top show the integrated central hole intensity around EPR offset = 0 MHz (integration window is marked by a black scale bar in the CHEESY ENDOR spectrum).}
\end{figure}

The dual AWG-based spectrometer enables the use of shaped pulses for both electron and nuclear excitation. This capability was essential for developing the CHEESY ENDOR experiment \cite{Stropp2025cheesy} with chirp RF excitation \cite{Stropp2025chirpRF}, which was not feasible with previous hardware (Fig.~\ref{fig:Qband1}a). Compared to conventional Davies ENDOR, the methods provide improved sensitivity and spectral resolution. The chirp RF pulse excites a significantly larger fraction of the ENDOR line, thereby increasing sensitivity, particularly for broad anisotropic spectra. This was demonstrated on a frozen solution of copper tetraphenylporphyrin (CuTPP), where intensity enhancements of up to 5.4 and 8.8 were observed for the directly coordinating $^{14}$N nuclei and the copper center ($^{63,65}$Cu), respectively. \cite{Stropp2025chirpRF} Additionally, using chirp echo detection resolves the full hole-burning pattern of the first inversion pulse, thus introducing a second (hyperfine or EPR offset) dimension in the ENDOR experiment via FFT of the echo.\cite{Stropp2025cheesy} This separates overlapping contributions from different nuclei, such as $^1$H and $^{63}$Cu in the copper protein ScoI$\cdot$Cu$^{2+}$, along the second axis, and enables disentangling of hyperfine and nuclear quadrupolar interactions for nuclei with $I>1/2$. The small copper nuclear quadrupole couplings, typically masked in ENDOR by the much larger copper hyperfine interaction, become visible in the spectra and can be estimated from the horizontal offsets of the copper peaks relative to the dashed diagonal lines (Fig. \ref{fig:Qband1}b). The multiplex advantage of chirp echo detection makes CHEESY ENDOR more sensitive than other 2D ENDOR techniques, which require sampling of two indirect dimensions. This is reflected in an approximately twofold SNR increase\cite{Stropp2025cheesy} for proton and nitrogen signals in ScoI compared to 2D Mims ENDOR\cite{Beer1980_Mimsvstau,Deblon2002_Mimsvstau} and HYEND\cite{Jeschke1995_HYEND,Yang2007_HYEND}.\\
The current setup is highly flexible in terms of experimental design. The RF dimension can be sampled non-uniformly, allowing coarse sampling in regions dominated by background or broad features ($^{63}$Cu), while allocating higher resolution to spectral regions containing narrow or informative transitions ($^1$H,$^{14}$N). In addition, multiple experimental parameters can be varied simultaneously with the RF frequency vector. If the approximate ENDOR spectrum is known, users can define frequency-dependent RF chirp bandwidths or adjust amplitude and pulse length for rectangular RF pulses to match the local linewidth, thereby maximizing sensitivity of cross-peaks in 2D ENDOR experiments such as TRIPLE.\cite{Mehring1987,Epel2000,Stropp2025chirpRF}\\
We envisage that the combination of shaped RF excitation coherent with MW excitation and the digitization of full echo transients opens new avenues for ENDOR methodology. Below we outline a few directions that are naturally supported by the present implementation:
\begin{itemize}
     \item The rectangular or Gaussian inversion pulse can be exchanged for other shaped pulses types, such as BURP pulses to increase inversion efficiency and ENDOR sensitivity. \cite{Tait2017}
     \item Beyond sensitivity gains from chirp excitation, also single-frequency ENDOR experiments may benefit from amplitude-shaped RF pulses enabled by the AWG. Such shaping can suppress artifacts arising from the sinc-like excitation profile of rectangular RF pulses, which is particularly advantageous in high-resolution $^{19}$F Mims ENDOR experiments. \cite{Kehl2025}
    \item Chirp RF pulses can also be directly integrated into time-domain ENDOR schemes to increase excitation bandwidth and thus improve sensitivity. \cite{Jeschke1995}
    \item Since arbitrary phases for each RF pulse can be chosen, specific coherence pathways (single quantum, multiple quantum, etc.) in time-domain ENDOR experiments can be detected unambiguously by appropriate RF phase cycling schemes. \cite{Hoefer1996,Zaenker2004,Sielaff2025, Kuzin2026}
    \item The implementation of RF $\pi$-pulse trains in time-domain ENDOR, combined with an appropriate RF phase-cycling scheme, may provide further insight into measured nuclear echo decay rates and their relationship to nuclear spin relaxation times $T_\mathrm{2n}$ as seen from recent advances. \cite{Kehl2025,Bogdanov2025,Sielaff2025}
\end{itemize}

\subsection{Increasing EPR sensitivity with echo train acquisition}

\begin{figure*}
\includegraphics[width = \textwidth]{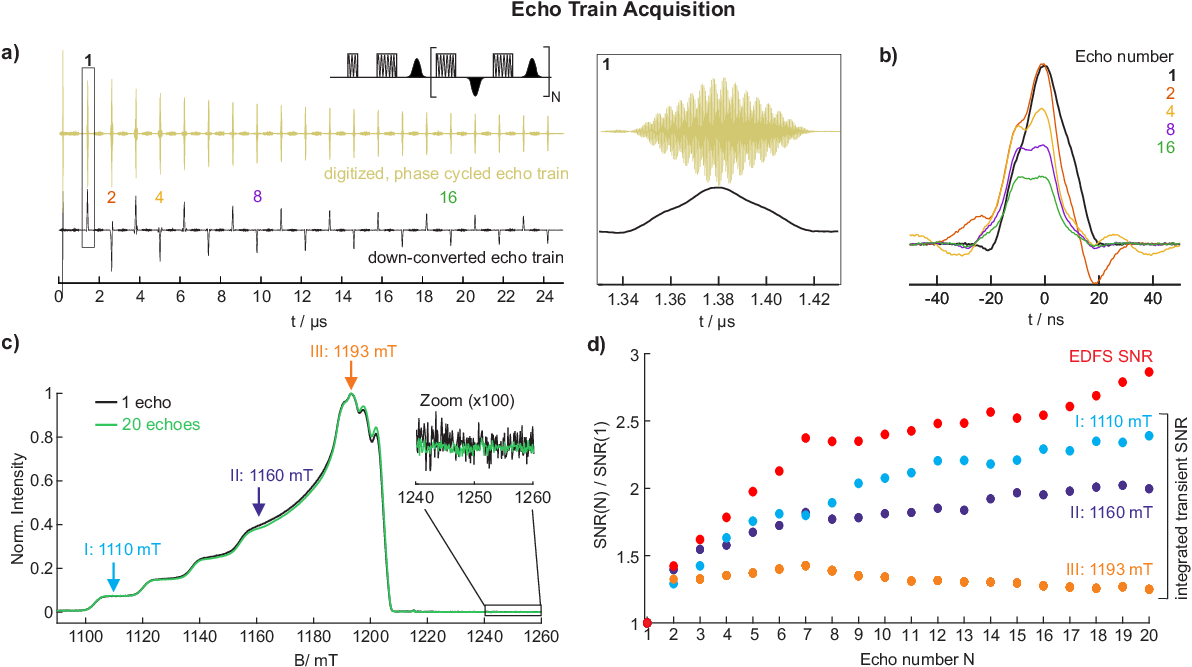}
\caption{\label{fig:Qband2} Echo train acquisition with 20 echoes of $^{63}$Cu-labeled ScoI$\cdot$Cu$^{2+}$. a) Transient as digitized and downconverted with a zoom into the first echo. b) Selected downconverted echoes from the transient centered around the echo maximum (even-numbered echoes were inverted). c) Field sweep spectrum with a zoom into the baseline showing a gain in SNR when averaging 20 echoes. d) SNR \textit{versus} the number of summed echoes for three field positions. Noise for I-III was determined from the standard deviation of 200 scans at the respective field position (integrated transient SNR). For the EDFS SNR noise was determined as standard deviation from off-resonance residual baseline fluctuations (1240-1260~mT). }
\end{figure*}

A common strategy in NMR to enhance the SNR is the acquisition and summation of echo trains.\cite{Carr1954,Meiboom1958,Vosegaard1997,Lefort2002,Hung2004,Wiench2008,Lim2002} Mentink-Vigier et al.\cite{MentinkVigier2013} demonstrated that this approach can also be applied to pulsed EPR measurements, although its broader use in EPR has remained limited,\cite{Pannier2000} inter alia because slow data transfer of transients on commercial spectrometers leads to substantial overhead that typically negates the potential sensitivity gain. Since our home-built spectrometer avoids data transfer overhead in transient detection, consequently, echo trains can be recorded as efficiently as single echoes.\\
The digitizer ADQ7 (with FWATD firmware) allows a maximum record length of 2~MSa, corresponding to a detection window of 200~$\upmu$s at the highest sampling rate of 10~GSa/s. In principle, this would permit the detection of echo trains containing up to 200 echoes with $\tau = 500$~ns. Note, owing to the 14-bit vertical resolution, this acquisition would generate approximately 4 MB of data per shot. Additionally, refocused echoes in EPR may decay on much shorter timescales than accessible. Here, the detection window was arbitrarily limited to 240~kSa. This corresponds to transient lengths of 24~$\upmu$s at 10~GSa/s or 48~$\upmu$s at 5~GSa/s, the latter mode still oversampling without loss of information or SNR and therefore here chosen as the standard acquisition setting. \\
To evaluate the performance of echo train acquisition (ETA) on the home-built spectrometer, an echo-train-detected field sweep was recorded for ScoI$\cdot$Cu$^{2+}$ (see Fig. \ref{fig:Qband2}). A phase-cycled and downconverted transient containing 20 echoes with $\tau = 600$~ns at the spectral maximum of the field sweep is shown in Fig.~\ref{fig:Qband2}a. Each echo exhibits a distinct lineshape (see Fig.~\ref{fig:Qband2}b): later echoes are increasingly affected by contributions from multiple coherence pathways excited by the  refocusing pulses whereas the first echo originates from a single pathway.\cite{Song2002} The echo-detected EPR spectrum in Fig.~\ref{fig:Qband2}c demonstrates a substantial improvement in baseline SNR when 20 echoes are integrated and averaged compared to integration of only a single echo. Calculating the SNR directly from the field sweep (IV in Fig.~\ref{fig:Qband2}d), using the off-resonance baseline fluctuation as the noise estimate, yields an SNR enhancement factor of 2.9 for summation of 20 echoes relative to a single echo. When the noise is determined from the echo transients of repeated scans at a fixed field position, the SNR enhancement depends strongly on the echo intensity (I-III in Fig.~\ref{fig:Qband2}d). At the field position with maximum echo intensity (1193~mT) the SNR enhancement already plateaus after the second echo at a value of approximately 1.4. This indicates that echo intensities within a single transient are consistent and appear affected only by pink detector noise. Averaging echo transients, however, suffers from small shot-to-shot fluctuations. Direct digitization of pulse trains at the AWG output exhibits similar behavior: for low-amplitude pulse trains and a limited number of shots, the SNR (using the pulse integrals as the signal) increases nearly ideally with the square root of the number of integrated pulses (Fig. \ref{fig:pulsefluct}). In contrast, for full-scale pulse trains and extensive averaging, slow drifts of the pulse integral, with amplitude changes below 1 \% of the pulse integral, become apparent and limit the achievable SNR improvement with pulse/echo trains. Although the origin of these fluctuations has not been fully identified, these measurements rule out the MW bridge as their source. We therefore hypothesize that the remaining fluctuations arise from small pulse-phase drifts or residual timing jitter between the pulse sequence and the acquisition window, although for a Hahn echo sequence we found the jitter to be limited to ca. 1-2 ps (Fig. \ref{fig:jitter_analysis}). Because these effects become apparent only for large signal amplitudes and after extensive averaging, they do not affect conventional EPR experiments, as confirmed by the SNR analysis with the Herasil sample (Tab. \ref{tab:spc_comparison} and Fig. \ref{fig:snrvsshots}) as well as the HYSCORE and ENDOR results in Figs. \ref{fig:autoHYSCORE} \& \ref{fig:Qband1}, respectively. The more than twofold SNR improvement observed at magnetic field positions with weaker echo intensities (1110 and 1160 mT) further demonstrates the substantial benefit of echo train acquisition for dilute systems or broad spectra that produce intrinsically low echo intensities, with potential for additional improvement.

\subsection{Pulsed dynamic nuclear polarization}

The integration of an Opencore NMR spectrometer\cite{Takeda2007,Takeda2008} into the system enables the implementation and development of pulsed DNP experiments at 330 mT (X band). DNP transfers the large Boltzmann polarization of electron spins to nuclear spins, thereby substantially enhancing NMR sensitivity.\cite{Overhauser1953,Abragam1978,Tan2019pulsedDNP} Whereas conventional DNP based on CW MW irradiation only requires a stable CW MW source and is now well established, pulsed DNP provides significantly greater flexibility and control over the electron spin dynamics. \cite{Corzilius2020} \\
In recent years, our spectrometer has served as a versatile platform for the development of broadband pulsed DNP sequences for static solids,\cite{Wili2022,Nielsen2024,Carvalho2026_longpulsedDNP} the experimental validation of a matrix-based Floquet description of pulsed DNP sequences,\cite{Camenisch2024} the optimization of DNP sequences using effective Hamiltonian approaches,\cite{Nielsen2025,Niccoli2026} and the investigation of spin diffusion processes governing the build-up of bulk nuclear polarization.\cite{Camenisch2026} We also showed that the spectrometer can autonomously learn to find optimal DNP sequences by using Bayesian optimization algorithms in conjunction with the software interface described above, both running in MATLAB.\cite{Carvalho2026_insitulearning} Although these studies were performed at comparatively low magnetic fields by modern NMR standards, the resulting methodological advances and improved theoretical understanding provide an important foundation for the further development and optimization of DNP at higher magnetic fields, which is of primary interest for most NMR applications.

\section{Conclusions}

We designed an X-/Q-band EPR/ENDOR/DNP spectrometer that enables shaped-pulse excitation for both electron and nuclear spins, as well as transient signal detection. The MW bridge is based on MW pulse generation with an AWG and detection at 1-2.5 GHz, followed by sequential frequency upconversion to the X- and Q-band ranges. Analysis of the MW bridge frequency response and spurious frequency components demonstrated that the spectrometer can be operated at 8.8-10.0~GHz and 32.6-35.0~GHz with high spectral purity in excitation and a dynamic range of $>50$~dBc in X band and up to 60~dBc in Q band for detection.\\
Comparison with commercial and other home-built EPR spectrometers showed that the bridge design is comparable in terms of sensitivity and excitation power, while offering substantially greater flexibility. The MATLAB-based, script-controlled spectrometer interface natively facilitates automation in a straightforward manner, as demonstrated for 4-pulse HYSCORE experiments. The acquisition of 2D CHEESY ENDOR  spectra using chirped MW and RF pulses highlights the full capabilities of AWG-based shaped-pulse excitation combined with transient echo detection. Furthermore, the ability to record and store transients with large acquisition windows enabled the implementation and evaluation of echo-train acquisition to enhance the sensitivity of pulsed EPR experiments. Together, these examples demonstrate that the spectrometer supports state-of-the-art methodologies while providing a versatile platform for future method development, including for pulsed DNP.\cite{Wili2020,Karas2026,Carvalho2026_insitulearning,Kuzin2026} Features such as tune mode, fully automated experiments, and an accessible programmable interface also make the spectrometer an efficient tool for routine application work, \cite{Inoue2025,Amini2025,Rout2026} supporting its growing user base and use cases in areas ranging from structural biology to catalysis, also by researchers without expertise in instrumentation or spectrometer development.

\section{Supplementary Material}

The supplementary material contains additional supplementary figures, Figs. S1 to S16, providing detailed spectrometer schematics, RF noise suppression and DNP tuning and matching circuits, and characterization of the microwave and RF frequency responses and spectral purity. Further details included are  comparative EPR sensitivity measurements, additional HYSCORE data, and analyses of signal averaging, amplitude fluctuations, and timing jitter.

\section{Acknowledgements}

Rene Tschaggelar and Lloyd Beeler are acknowledged for the design and fabrication of the trigger and relay control board as well as helpful discussions on the bridge setup. Oliver Oberhänsli is acknowledged for the machining of the soft-iron pole shoes for the magnet and the help in assembling the MW bridge. DK acknowledges funding from ETH research grant ETH-35 22-1.

\section*{Data Availability Statement}

The data, code, and CAD files that support the findings of this study are openly available on Zenodo at https://zenodo.org/doi/10.5281/zenodo.24712051, reference number \cite{opensourcedata}.

\appendix

\section{Generation of RF pulses and their phases} \label{app:Rfpulsegen}

For each RF pulse, the user specifies the start time $t_\mathrm{start}$, pulse length $t_\mathrm{p}$, and, for rectangular monochromatic pulses, the amplitude $a$ and frequency $\nu_\mathrm{RF}$. Optionally, a user-defined phase $\phi_\mathrm{user}$ (default: 0) and a rotating-frame frequency $\nu_\mathrm{rot.\;frame}$ can be defined. The pulse phase at the start of the pulse is then

\begin{equation}
\phi(t_\mathrm{start})=\phi_\mathrm{user}+2\pi\nu_\mathrm{rot.\;frame}\;t_\mathrm{start}.
\label{eq}
\end{equation}

\begin{figure}[h!]
\includegraphics[width = 0.45\textwidth]{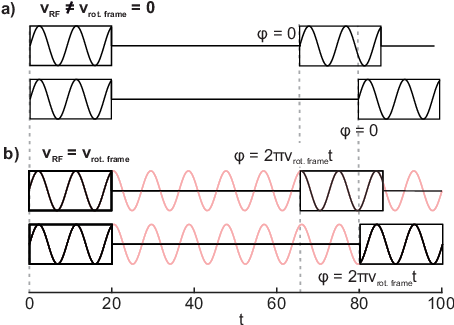}
\caption{\label{fig:RFphasepulse} Illustration of the implementation of RF pulse phases $\phi$ for $\phi_\mathrm{user} = 0$ with the rotating-frame frequency, $\nu_\mathrm{rot.\;frame}$, for the cases $\nu_\mathrm{rot.\;frame}=0$ (a) and $\nu_\mathrm{rot.\;frame}=\nu_\mathrm{RF}$ (b).}
\end{figure}

For $\nu_\mathrm{rot.\;frame}=0$, the pulse phase is independent of its position in the sequence (Fig. \ref{fig:RFphasepulse}). In contrast, $\nu_\mathrm{rot.\;frame}=\nu_\mathrm{RF}$ is equivalent to gating a phase-coherent continuous RF waveform, as implemented in commercial spectrometers. More generally, the rotating-frame frequency shifts the time-domain ENDOR\cite{Hoefer1986} signals to $\nu_\mathrm{RF}-\nu_\mathrm{rot.\;frame}$, thereby facilitating its separation from background contributions.

\section{Description of spectrometers used in the sensitivity comparison\label{sec:spc}}

The X-band comparison was performed with an ElexSys E680 EPR spectrometer with selectable 20/200 MHz analogue filters. X-band pulses were amplified with a 1 kW TWT 117X amplifier (about 1.5 kW actual peak power). An Oxford CF935P helium flow cryostat was used for sample cooling. \\
The Q-band comparison was performed with the home-built ultra-wideband (UWB) spectrometer built by Andrin Doll\cite{Doll2017} equipped with a M8190A 12~GSa/s AWG (Keysight) and an ADQ32 digitizer (SP Devices) running at 4 GSa/s. Pulses are amplified with a 187Ka 150~W TWT amplifier. The spectrometer is running with a F9014 protection switch (Kratos) and a MLB2640G3431 LNA (Meuro RF) in the detection arm. An Oxford CF935P helium flow cryostat is used for sample cooling. \\
The other Q-band spectrometer in the comparison is a Bruker ElexSys-II E580 spectrometer equipped with 500~MSa/s PatternJet-II unit and 2 GSa/s SpecJet-II digitizer with selectable 20/200 MHz analogue filters. Q-band pulses were amplified with a 150 W TWT 187Ka amplifier (169 W actual peak power), that is connected with WR28-waveguides to the bridge instead of the standard coaxial cables for reduction of MW losses. The original LNA and protection switch were upgraded to a MLB2640G3431 LNA (Meuro RF) and a F9014 protection switch (Kratos), such that all spectrometers have these parts in common. A cryogen-free variable temperature EPR cryostat (Cryogenics Ltd.) is used for sample cooling.

\section{RF test equipment\label{sec:RFtestequipment}}

MW power levels were measured with a 4378 power meter using a calibrated 8487A power sensor (both Hewlett Packard, Palo Alto, USA). MW bridge characteristics and S-Parameters, including S$_{21}$, were determined with a 8722ES S-Parameter Network Analyzer (Hewlett Packard) with a frequency range from 50 MHz to 40 GHz and a FSEK30 Spectrum Analyzer (Rohde \& Schwarz, Munich, Germany) with  a frequency range from 20 Hz to 40 GHz. The MW power losses reported in the manuscript were measured using the network analyzer and are specified at the relevant operating frequencies: 1.5 GHz (IF), 9.5 GHz (X-band), and 34.5 GHz (Q-band). \\

\section{3D model of the spectrometer}
The publicly available 3D model of the spectrometer was created in Autodesk Inventor 2026 (Autodesk, San Rafael, CA, USA). The assembly incorporates component models provided by the manufacturers as well as custom-designed models generated from available datasheets and technical drawings of commercial products.\cite{opensourcedata}

\section*{References}
\bibliography{F241_spc,instrumentation}

\clearpage
\onecolumngrid

% change figure and table counting for SI
\renewcommand{\thefigure}{S\arabic{figure}}
\setcounter{figure}{0}
\renewcommand{\thetable}{S\arabic{table}} 
\setcounter{table}{0}
\setcounter{page}{0}

% ============================================================
% Reset REVTeX front matter for Supporting Information
% ============================================================

\makeatletter

% Reinitialize all internal front-matter data
\frontmatter@init

% Restore commands disabled by the first \maketitle
\let\title\frontmatter@title
\let\author\frontmatter@author
\let\maketitle\frontmatter@maketitle

% \affiliation has no separate frontmatter@... wrapper,
% so restore its original REVTeX definition
\def\affiliation{%
  \frontmatterverbose@sw{\typeout{\string\affiliation}}{}%
  \move@AU\move@AF
  \begingroup
  \cat@comma@active
  \@affiliation
}

\makeatother

% ============================================================
% Supporting Information front matter
% ============================================================

\title{Supplementary Material\\[1ex]
A pulsed electron paramagnetic resonance and dynamic nuclear polarization spectrometer with shaped microwave and radiofrequency pulses}

\author{Julian Stropp}
\affiliation{Institute of Molecular Physical Science, ETH Zurich, Vladimir-Prelog-Weg 2, 8093 Zurich, Switzerland}
\author{Nino Wili}%
\affiliation{Institute of Molecular Physical Science, ETH Zurich, Vladimir-Prelog-Weg 2, 8093 Zurich, Switzerland}
\affiliation{Interdisciplinary Nanoscience Center (iNANO) and Department of Chemistry, Aarhus University, Gustav Wieds Vej 14, 8000 Aarhus C, Denmark}
\author{Hugo Karas}%
\affiliation{Institute of Molecular Physical Science, ETH Zurich, Vladimir-Prelog-Weg 2, 8093 Zurich, Switzerland}
\author{Philipp Pestlin}%
\affiliation{Institute of Molecular Physical Science, ETH Zurich, Vladimir-Prelog-Weg 2, 8093 Zurich, Switzerland}
\author{Andrin Doll}%
\affiliation{PSI Center for Neutron and Muon Sciences CNM, Forschungsstrasse 111, 5232 Villigen, Switzerland}
\author{Niels Chr. Nielsen}%
\affiliation{Interdisciplinary Nanoscience Center (iNANO) and Department of Chemistry, Aarhus University, Gustav Wieds Vej 14, 8000 Aarhus C, Denmark}
\author{Gunnar Jeschke}%
\affiliation{Institute of Molecular Physical Science, ETH Zurich, Vladimir-Prelog-Weg 2, 8093 Zurich, Switzerland}
\author{Daniel Klose}
\email{daniel.klose@phys.chem.ethz.ch}
\affiliation{Institute of Molecular Physical Science, ETH Zurich, Vladimir-Prelog-Weg 2, 8093 Zurich, Switzerland}

\maketitle

\clearpage

% ============================================================
% Supporting Information
% ============================================================

\begin{figure*}
\includegraphics[width = \textwidth]{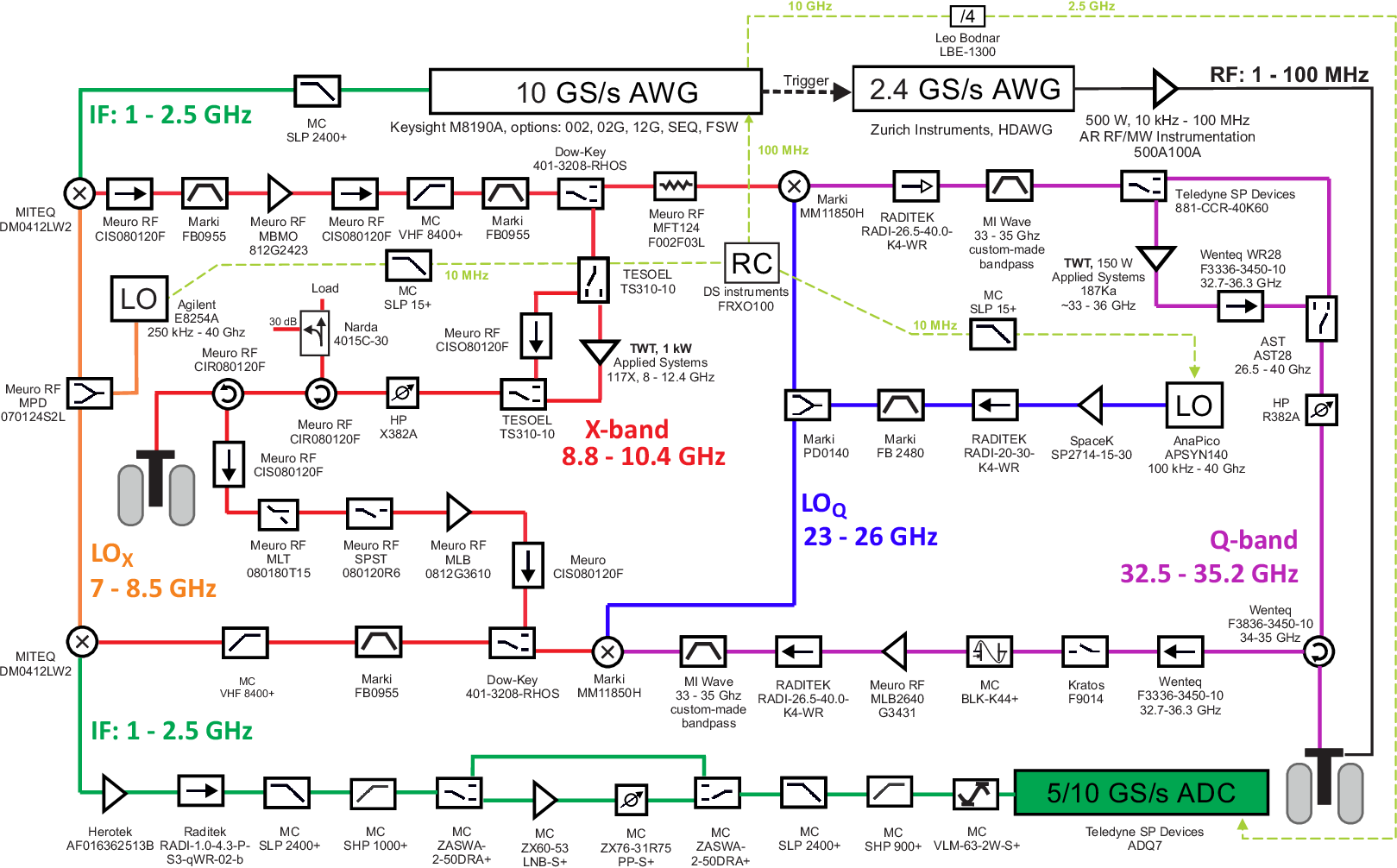}
\caption{\label{fig:fullscheme}Scheme of the spectrometer MW bridge with all components. For clarity of the scheme, the single magnet is depicted twice (for X and Q band separately). Suppliers: Agilent (now Keysight Technologies), AnaPico (now Keysight Technologies), AR RF/MW Instrumentation (Souderton, USA), AST (Kingston, Canada), Dow-Key Microwave (Ventura, USA), Herotek (San Jose, USA), HP (Palo Alto, USA), Keysight Technologies (Santa Rosa, USA), Kratos (San Diego, USA), Leo Bodnar (Duncote, UK), Mini Circuits (Brooklyn, USA), Marki Microwave (Morgan Hill, USA), Mi-Wave (St. Petersburg, USA), Meuro RF (Chengdu, China), Narda-MITEQ (Hauppauge, USA), Raditek (San Jose, USA), SpaceK Labs (Santa Barbara, USA), Teledyne SP Devices (Linköping, Sweden), Teledyne Technologies (Thousand Oaks, USA), TESOEL (Stockholm, Sweden), WENTEQ Microwave Corporation's (Monrovia, USA), Zurich Instruments (Zurich, Switzerland).}
\end{figure*}

\begin{figure*}
\includegraphics[width = \textwidth]{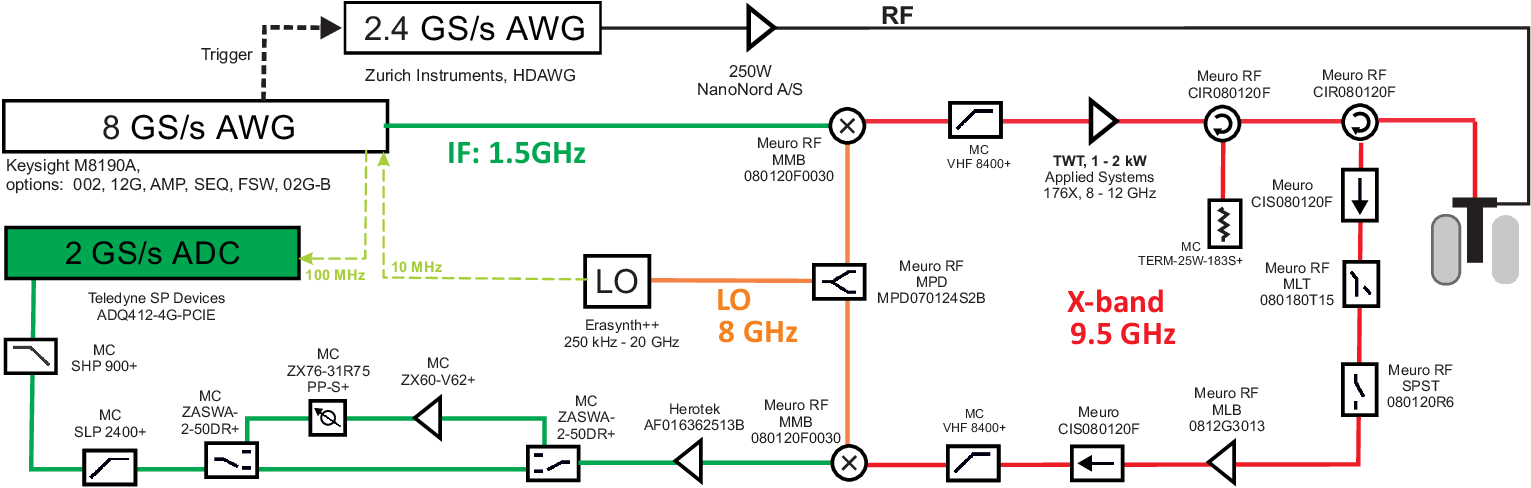}
\caption{\label{fig:Aarhus_spc}Schematic of the spectrometer MW bridge of the spectrometer built at Aarhus University. For component manufacturers, see the caption of Fig.~\ref{fig:fullscheme}. The spectrometer operates with an older version of the control software, and support for the older ADQ412 digitizer is not included in the version of the software deposited on Zenodo.\cite{opensourcedata} For DNP experiments a SpinCore iSpin-NMR console (SpinCore Technologies Inc., Gainesville, FL) with an NanoNord RF amplifier is connected to the ENDOR probehead and triggered by a marker channel of the MW AWG.}
\end{figure*}

\begin{figure*}
\includegraphics[width = 0.4\textwidth]{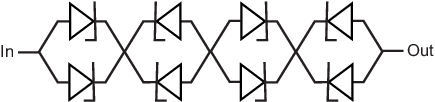}
\caption{\label{fig:RFdiodebox} Scheme of the diode circuit employed for RF amplifier noise suppression. All eight Zener diodes are of the model TTI 1F6 ZY22.}
\end{figure*}

\begin{figure*}
\includegraphics[width = 1\textwidth]{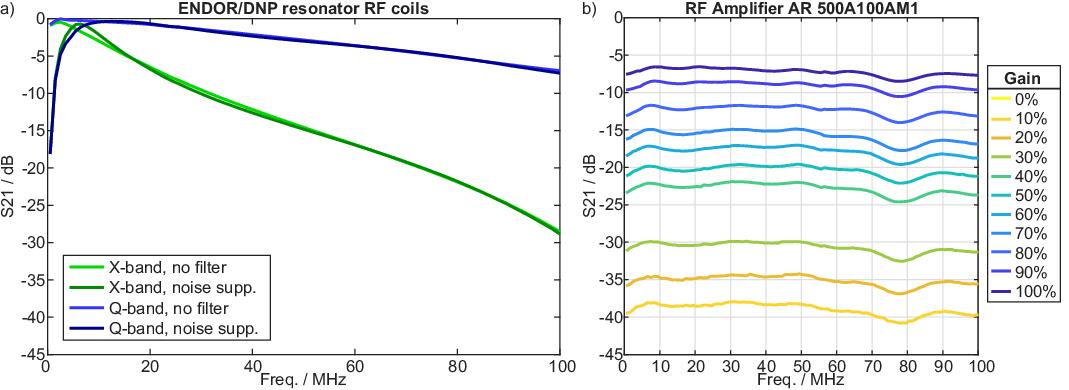}
\caption{\label{fig:RF_characterization} RF frequency profiles, in a) of the unmatched X and Q band resonators with and without the noise suppression circuit shown in Fig. \ref{fig:RFdiodebox}, and in b) for the 500 W RF amplifier for different gains, measured with -60 dB attenuation.}
\end{figure*}

\begin{figure*}
\includegraphics[width = 1\textwidth]{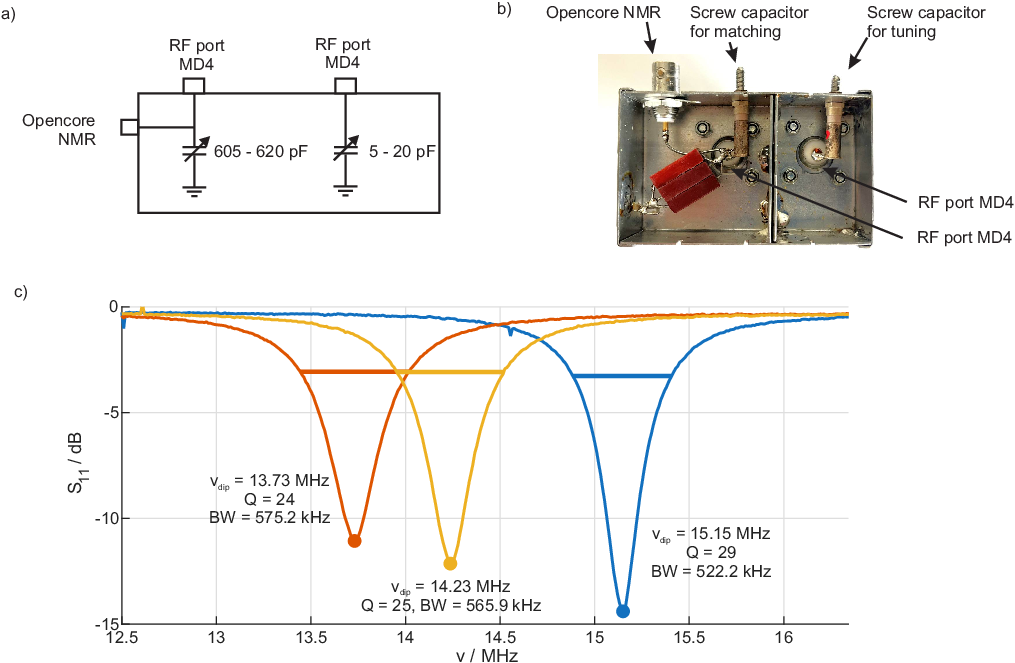}
\caption{\label{fig:tune_match} Scheme (a) and Picture (b) of the tuning \& matching box for proton frequencies at around 14 MHz in X band to enable proton DNP measurements with the OpenCore NMR console and the MD4 ENDOR resonator. The capacitance for tuning and matching is adjusted by the tunable capacitors. (c) The frequency response ($S_{11}$) was measured at the OpenCore NMR port of the tuning and matching network connected to the MD4 resonator, with a frozen solution of 40 µL TEMPOL in a 1:1 water–glycerol mixture placed inside the cavity. The RF resonance dip frequency can be tuned between 13.7 and 15.2 MHz, with an associated maximum quality factor $Q \approx 25$.}
\end{figure*}

\begin{figure*}
\includegraphics[width = 0.9\textwidth]{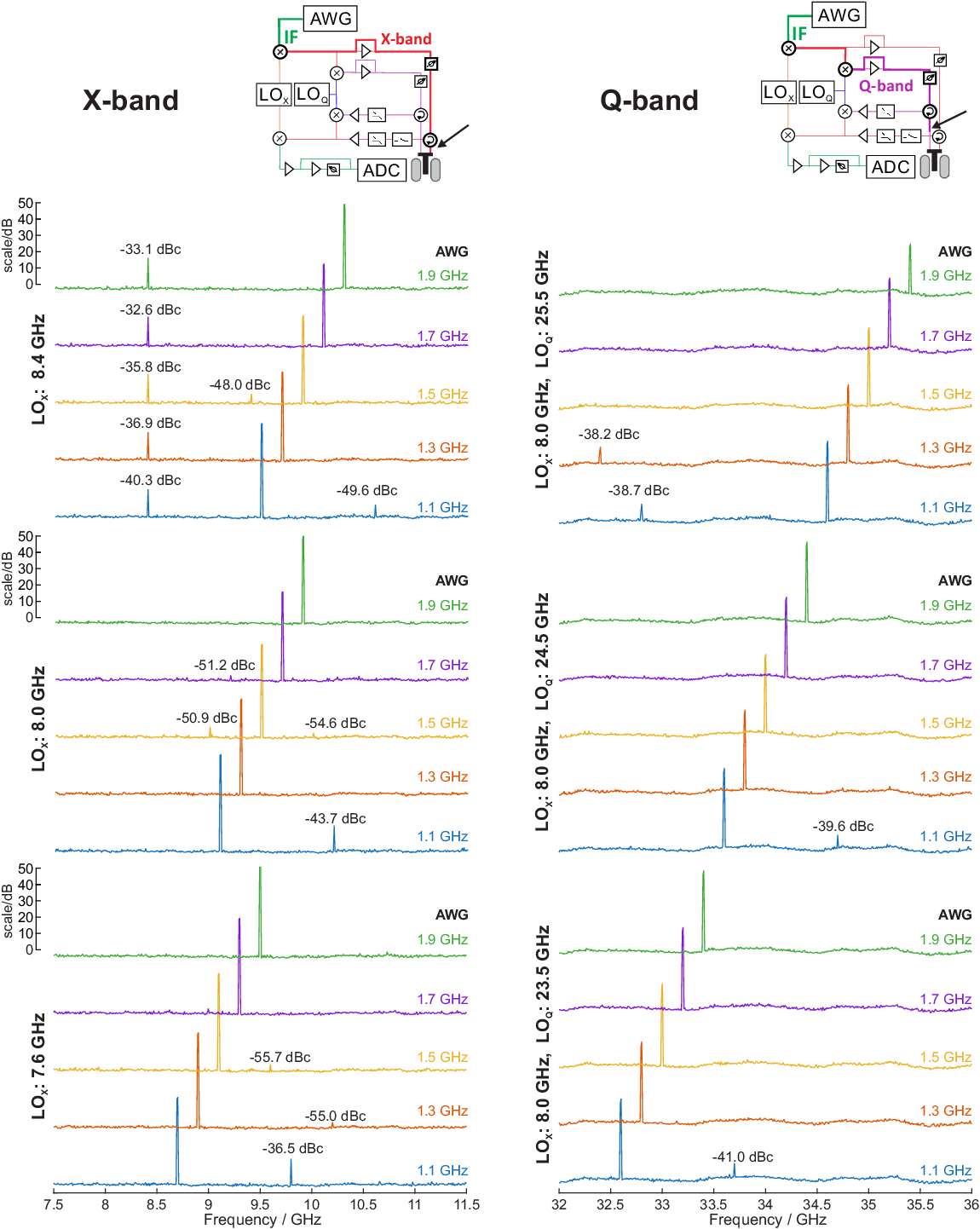}
\caption{\label{fig:FESK30_up} Spectral analysis of the excitation arm in X-band (left) and Q-band (right) mode for multiple AWG waveform frequencies ranging from 1.1 to 1.9~GHz and LO frequency settings spanning the full excitation bandwidth of the spectrometer. Spurious signals (annotated) are typically below -50~dBc (desired signal/carrier not annotated), except when operating near the edges of the spectrometer bandwidth (either IF or X-/Q-band excitation ranges).}
\end{figure*}

\begin{figure*}
\includegraphics[width = \textwidth]{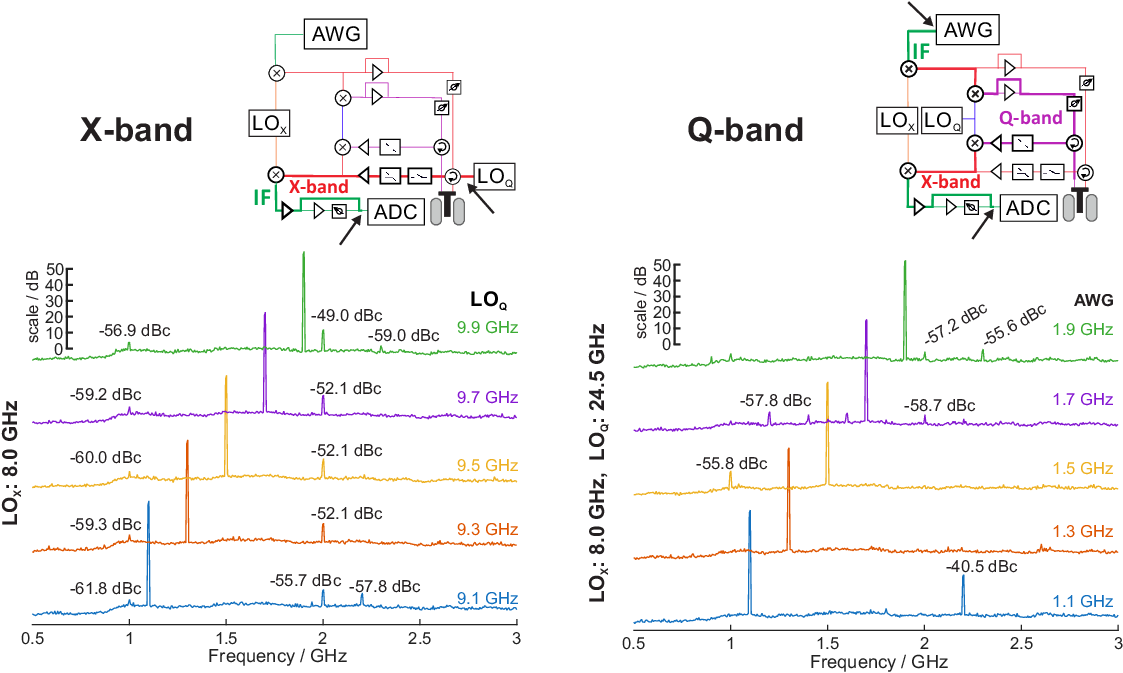}
\caption{\label{fig:FESK30_down}Spectral analysis of the detection arm in X-band (left) and Q-band (right) mode for IF ranging from 1.1 to 1.9 GHz. Spurious signals (annotated) are typically at or below -50~dBc (desired signal/carrier not annotated). For X-band measurements, $\mathrm{LO_Q}$ (Apsyn140, AnaPico) was used as a source at X-band frequencies and directly feeded into the detection arm. In Q band the whole bridge was measured with AWG output frequencies at 1.1 to 1.9~GHz and LO frequencies of 8.0 and 24.5~GHz for up- and downconversion.}
\end{figure*}

\begin{figure*}
\includegraphics[width = 0.7\textwidth]{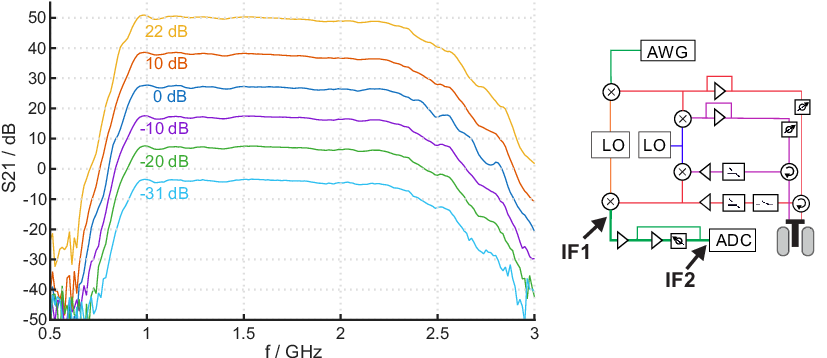}
\caption{\label{fig:VGstage} Frequency response ($S_{21}$ measurements) of the IF part of the detection arm between X-band mixer (IF1) and digitizer (IF2) for different levels of amplification/attenuation in the Video Gain stage consisting of an bypass amplifier and an digital step attenuator.}
\end{figure*}

\begin{figure*}
\includegraphics[width = \textwidth]{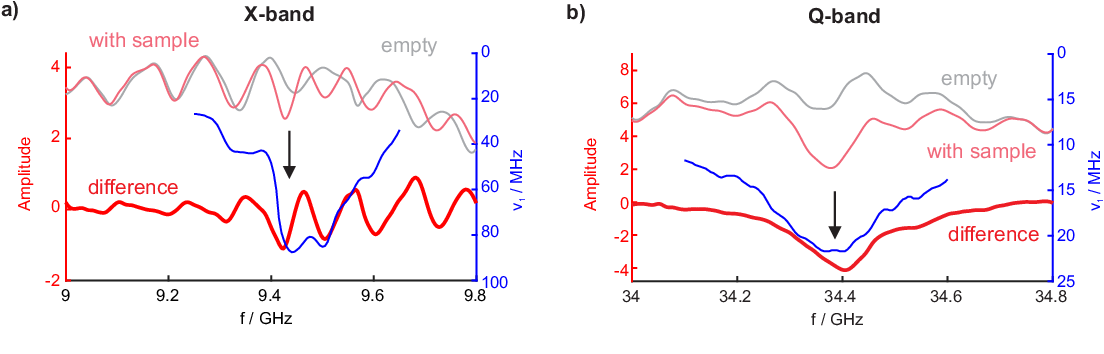}
\caption{\label{fig:tuning_SI} Alternative data visualization of the X-band (a) and Q-band (b) tuning profiles shown in Fig.~\ref{fig:tune_nut}a. The envelope of the digitized 800~MHz chirp pulse is plotted for the resonator with and without the sample, together with their difference. The resonator profiles (blue) were obtained from on-resonance frequency-stepped nutation experiments. The center frequency of the resonator dip is indicated by an arrow. In X band, the dip is barely visible in the tuning profile because it is obscured by standing waves due to reflections from the MS3 resonator (cf. Fig.~\ref{fig:freqresonse}).}
\end{figure*}

\begin{figure*}
\includegraphics[width = 0.85\textwidth]{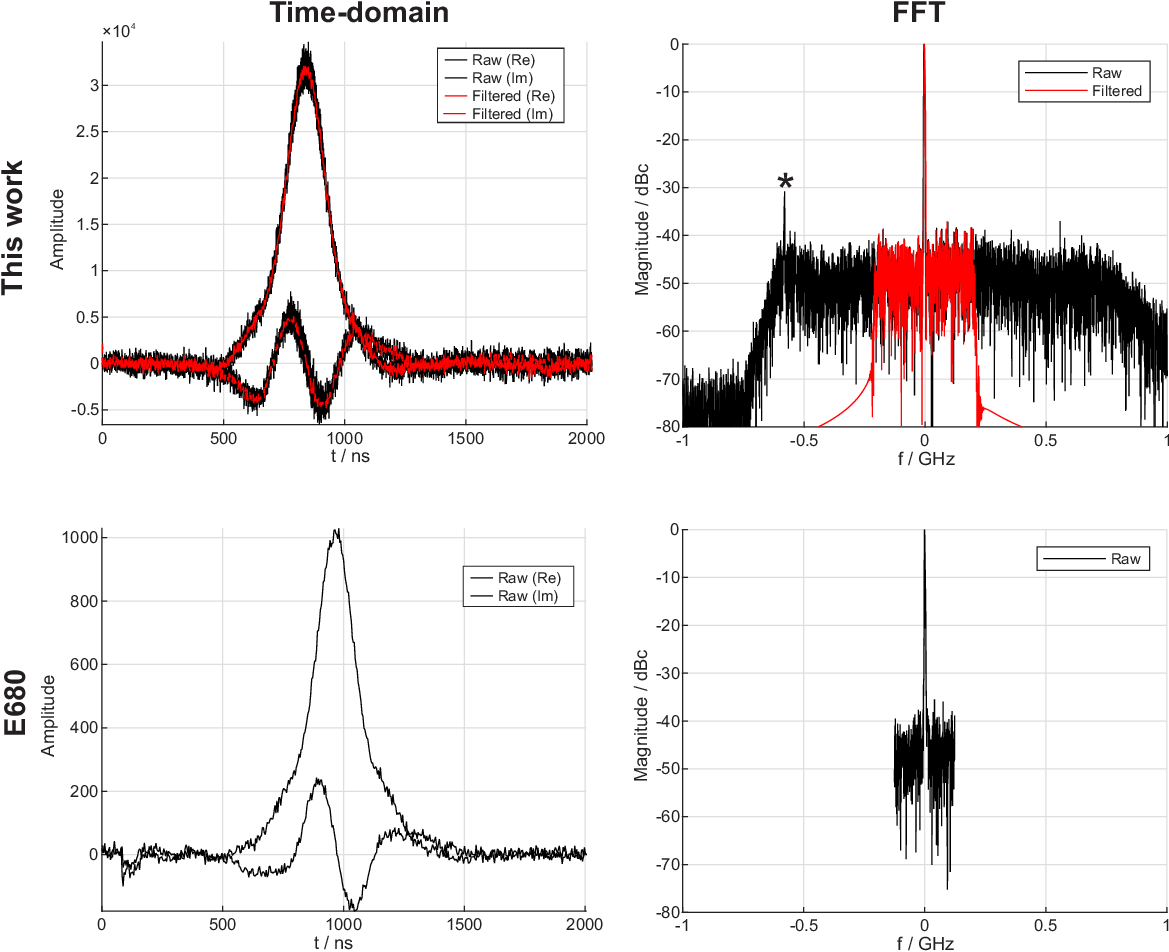}
\caption{\label{fig:transient_fft_Xband} X-band echo transients recorded with two EPR spectrometers in the time domain after downconversion (left) and after Fourier transformation with correction of the frequency axis by the IF (right). A Hahn echo sequence with 48/96 ns pulses and $\tau=$1000 ns was used, employing 2-step phase cycling and averaging over ten shots. For the spectrometer presented in this work (10 GSa/s sampling rate), the FFT of the raw data reveals the instantaneous bandwidth (−0.5 to 0.7 GHz), which is determined by the analog filters preceding digitization. Application of a 400 MHz digital bandpass filter (red; equivalent to 200 MHz low-pass filtering) reduces the effective noise bandwidth, thereby improving the SNR and producing data directly comparable to measurements acquired with the E680 system, which uses 200 MHz analog filtering. The asterisk (*) marks an artifact caused by ADQ7 digitizer interleaving.}
\end{figure*}

\begin{figure*}
\includegraphics[width = 0.85\textwidth]{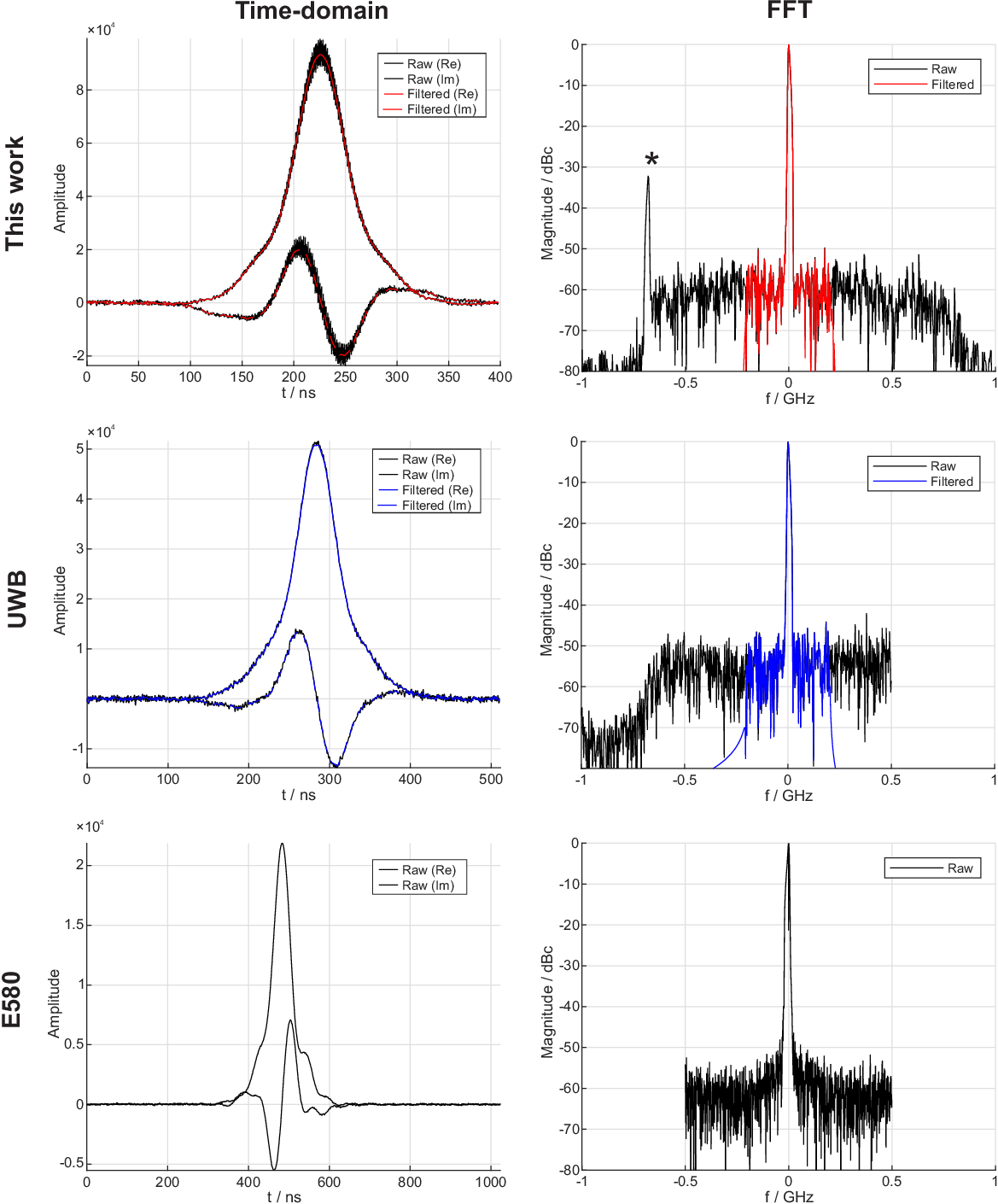}
\caption{\label{fig:transient_fft_Qband} Q-band echo transients recorded with three EPR spectrometers in the time domain after downconversion (left) and after Fourier transformation with correction of the frequency axis by the IF (right). The UWB system based on direct translation of IF-generated pulses to Q-band frequencies, without Q-band filtering, exhibits a higher noise level over a larger frequency range than the system presented in this work. This increased noise contribution is further folded into the detected bandwidth as a consequence of the 4 GSa/s sampling rate. The 200 MHz analog filter of the E580 system is barely visible, likely because it stays below the 8-bit digitizer quantization level. The asterisk (*) marks an artifact caused by ADQ7 digitizer interleaving.}
\end{figure*}

\begin{figure*}
\includegraphics[width = \textwidth]{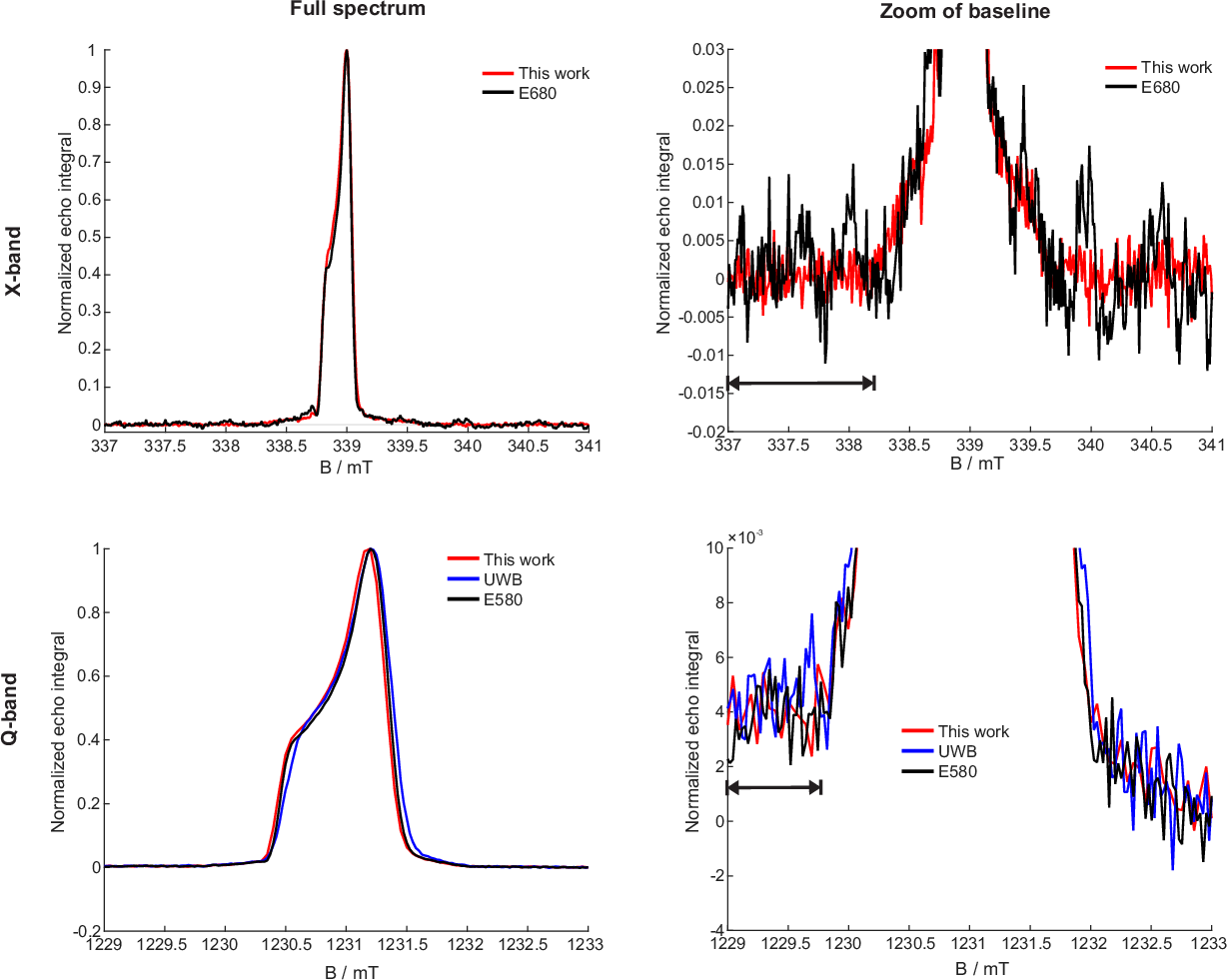}
\caption{\label{fig:Bsweep_EDFS} Echo-detected field-sweep (EDFS) EPR spectra measured in X band (top) and Q band (bottom) for the sensitivity comparison of different EPR spectrometers. A Hahn echo sequence with 48/96 ns pulses and $\tau = 1000$ ns was used, with 2-step phase cycling and averaging over ten shots. The enlarged baseline regions (right panels) show the ranges used for noise calculation, indicated by two-sided arrows. The X-band spectrum recorded with the commercial E680 system exhibits increased baseline fluctuations, resulting in a lower SNR for the EDFS (see Table \ref{tab:spc_comparison}). The EDFS show a residual magnetic field offset.}
\end{figure*}

\begin{figure*}
\includegraphics[width = \textwidth]{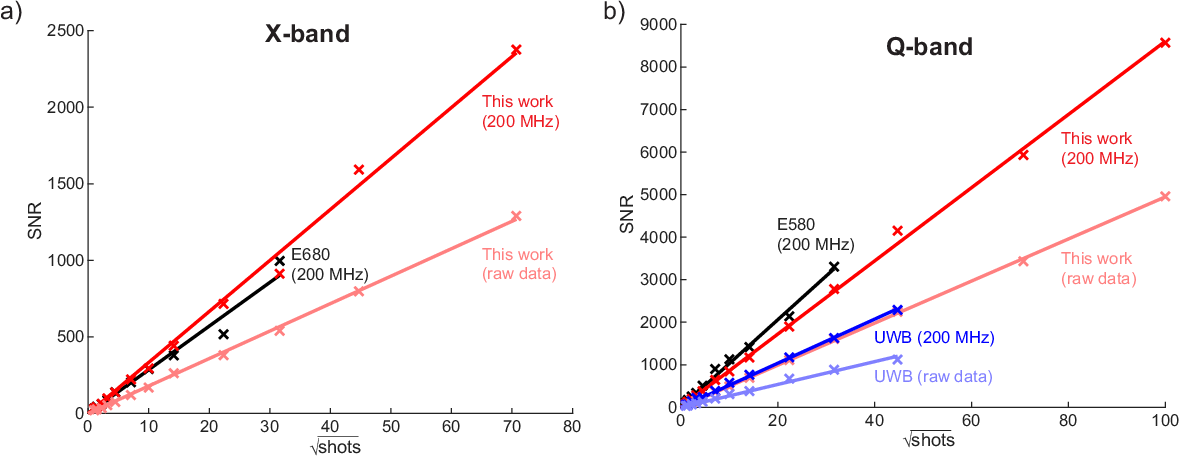}
\caption{\label{fig:snrvsshots} Comparison of transient SNR vs. square root of shots for pulse EPR spectrometers at a) X-band and b) Q-band frequencies. The transient SNR is calculated from the echo amplitude divided by the standard deviation of the noise in the baseline outside the echo. For spectrometers with digital downconversion from detection at IF, the SNR is calculated once without filtering (raw data) and once with the 200 MHz low pass filter (200 MHz).}
\end{figure*}

\begin{figure*}
\includegraphics[width = \textwidth]{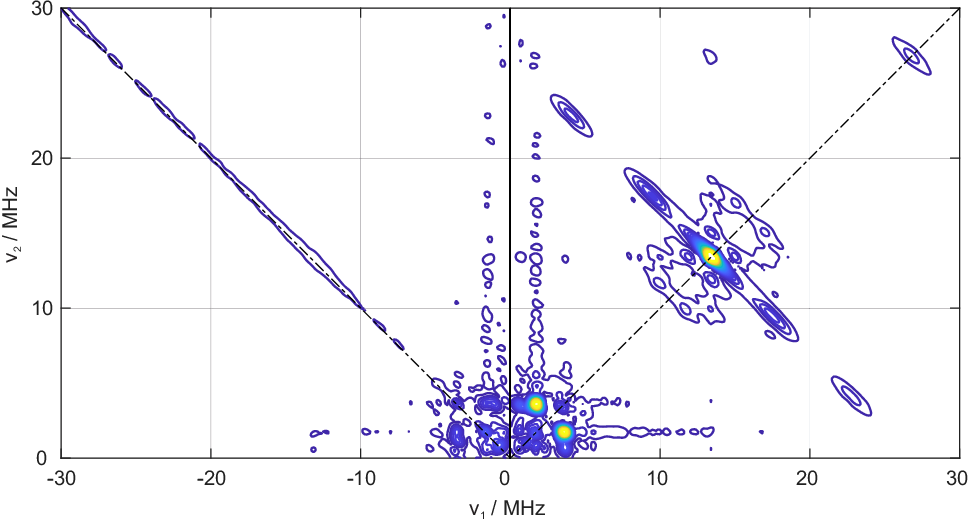}
\caption{\label{fig:HYSCORE2ndBpos}HYSCORE spectrum with $\tau$ values $(152 + 184 + 192)$ ns from \textit{autoHYSCORE} of $^{63}$Cu-labeled ScoI$\cdot$Cu$^{2+}$ at 313.3~mT and 20~K.}
\end{figure*}

\begin{figure*}
\includegraphics[width = 0.9\textwidth]{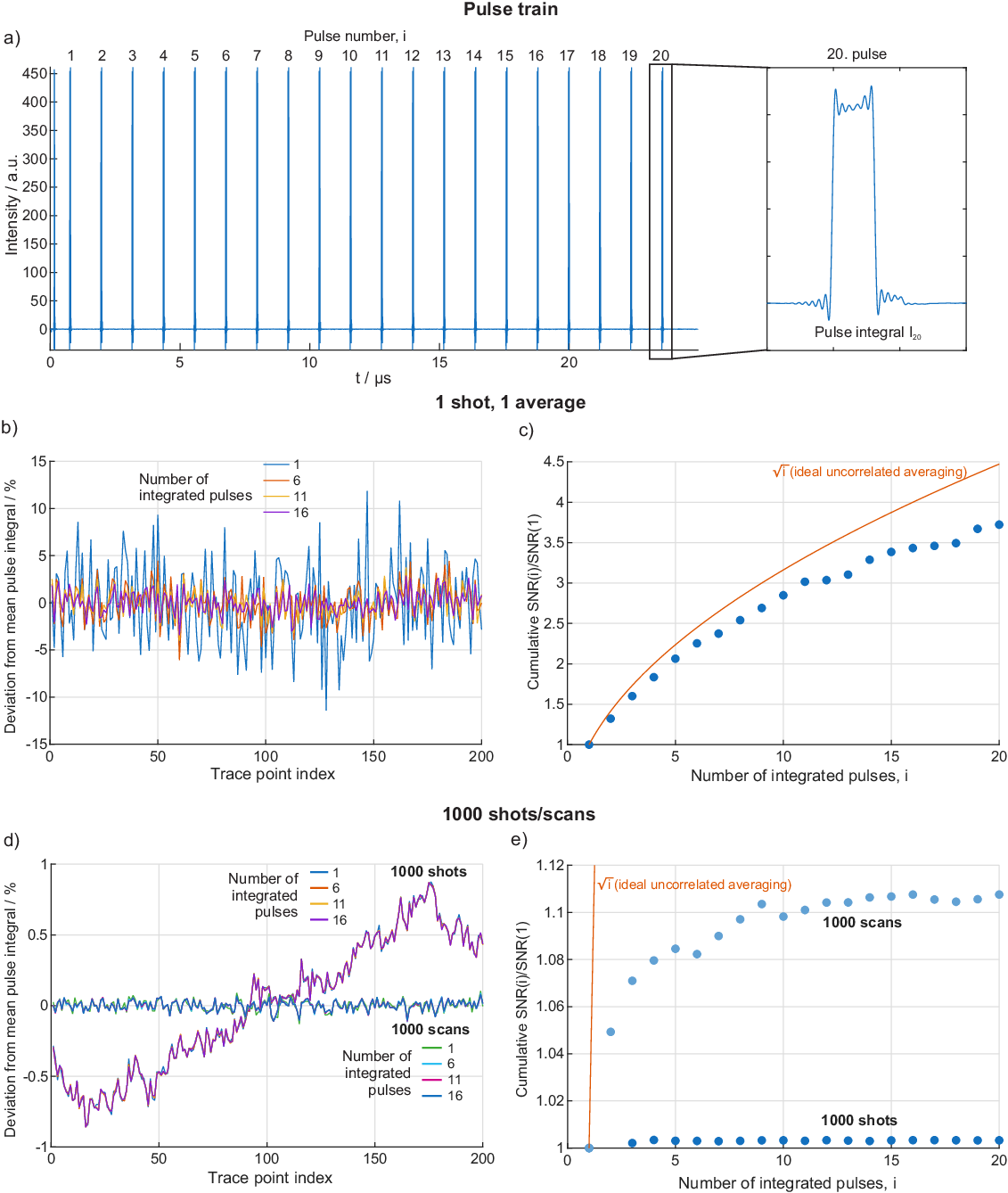}
\caption{\label{fig:pulsefluct} Signal averaging behavior investigated by directly digitizing pulse trains generated by the AWG (without the MW bridge). (a) Digitally downconverted transient of a pulse train consisting of twenty 32 ns pulses. The inset shows a magnified view of the 20$^{th}$ pulse. (b,c) Analysis of pulse train fluctuations with 15 \% AWG output scale, acquired with 1 shot and 1 scan using 2-step phase cycling to suppress the DC offset. (b) Relative deviation of the cumulative pulse integral from its mean over 200 consecutive acquisitions for different numbers of integrated pulses ($i = $1, 6, 11, and 16) within the pulse train. As more pulses are integrated, the fluctuations decrease, consistent with statistical averaging. (c) Cumulative SNR corresponding to (b), defined as the mean cumulative pulse integral divided by its standard deviation over the acquisition series, as a function of the number of integrated pulses. (d,e) The same analysis as in (b,c) performed at full AWG output scale with averaging over 1000 shots or 1000 scans. At high signal levels, slow amplitude drifts of less than 1 \% dominate the remaining fluctuations. As a result, integrating additional pulses within a pulse train yields only a marginal increase in SNR, demonstrating that the uncorrelated pulse noise has already been suppressed and that the measurement is limited by a low-frequency drifts rather than random noise.}
\end{figure*}

\begin{figure*}
\includegraphics[width = 0.75\textwidth]{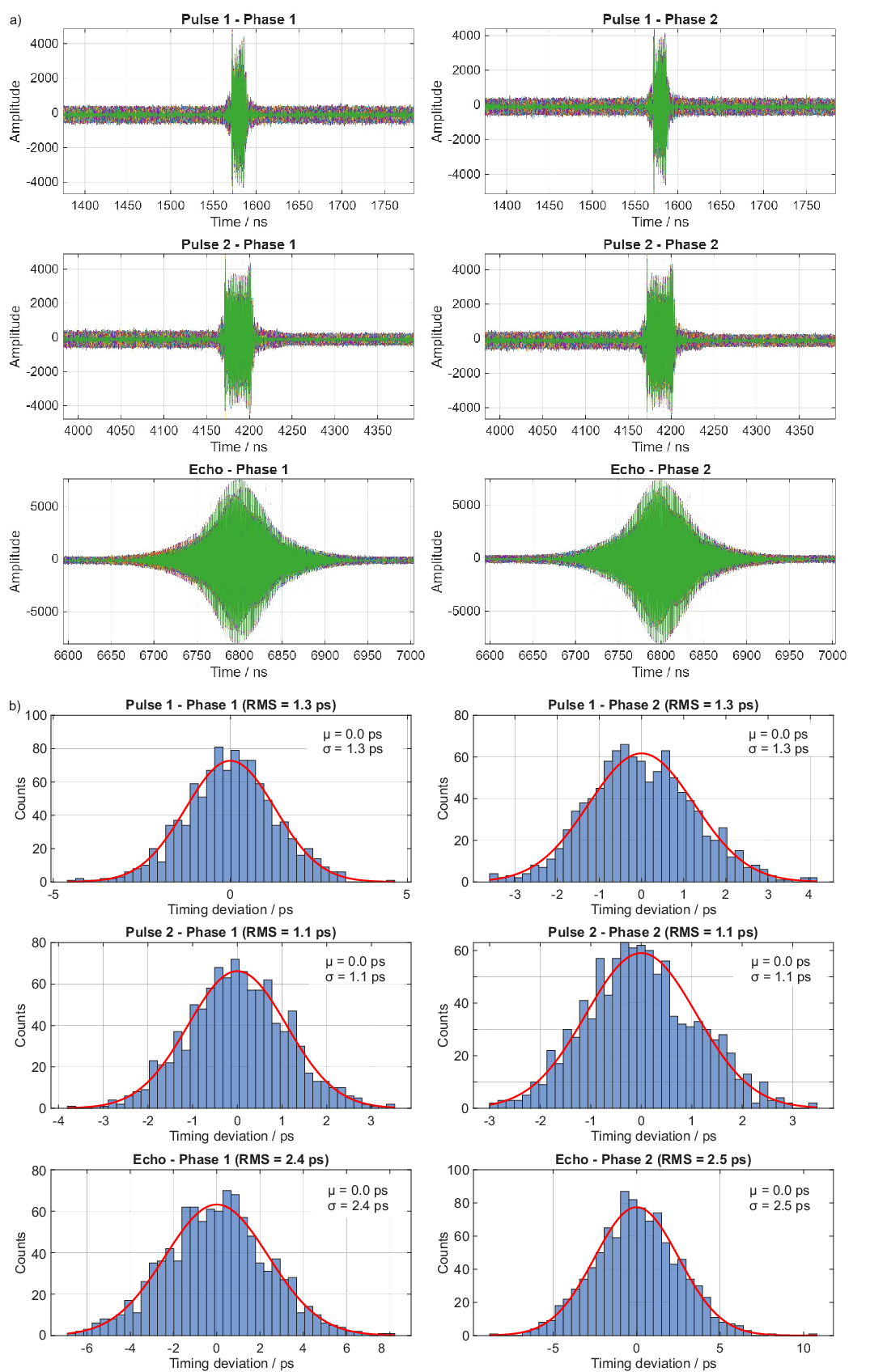}
\caption{\label{fig:jitter_analysis} Time-domain jitter analysis. a) Raw data of 1000 single shots from the Hahn echo sequence, 2 pulses and the spin echo (Herasil), detected at an IF frequency of 1.5 GHz with 5 GSa/s. b) Root-mean-square (RMS) jitter analysis based on optimized sub-sample time displacement of each waveform compared to the mean displacement over all waveforms. Histograms show the distributions over the 1000 signals (single shots), with Gaussian fits (red) with mean and standard deviation given in each panel. The spin echoes (bottom) exhibit a larger phase dispersion compared to the rectangular MW pulses (top) and retain information of both the excitation and refocusing pulses. Additionally, the echoes are sensitive to temporal fluctuations of oscillator phase over the duration of the pulse sequence. Accordingly, the uncertainty in determining the time displacements and hence the standard deviation rises at a similar noise level.}
\end{figure*}

\end{document}